\documentclass[11pt]{article}
\usepackage{amsmath,amssymb,amsthm}
\usepackage[margin=1.1in]{geometry}
\usepackage{xcolor,graphicx,booktabs,enumitem}
\usepackage[colorlinks=true,linkcolor=blue!60!black,citecolor=blue!60!black,urlcolor=blue!60!black]{hyperref}
\newtheorem{theorem}{Theorem}[section]
\newtheorem{lemma}[theorem]{Lemma}
\newtheorem{proposition}[theorem]{Proposition}
\newtheorem{corollary}[theorem]{Corollary}
\theoremstyle{definition}
\newtheorem{definition}[theorem]{Definition}
\theoremstyle{remark}
\newtheorem{remark}[theorem]{Remark}
\newcommand{\Zl}{\mathbb{Z}_L}
\newcommand{\Nc}{N_c}
\newcommand{\dn}{\downarrow}
\newcommand{\up}{\uparrow}
\newcommand{\ran}{\operatorname{ran}}
\newcommand{\dist}{\operatorname{dist}}
\newcommand{\Id}{\mathbf 1}
\allowdisplaybreaks
\title{Klein-projector chains at every rank:\\ exact ground spaces and a uniform spectral gap}
\author{Deren Liu\\ \small School of Physical and Mathematical Sciences, Nanyang Technological University, Singapore}
\date{}

\begin{document}
\maketitle

\begin{abstract}
For every integer $p\ge2$ we study the spin-$\tfrac12$ ring whose
Hamiltonian is the sum of the projectors onto maximal total spin of
$p{+}1$ consecutive sites. The first two members are the
Majumdar--Ghosh chain and the Hida--Affleck model, and every member
carries $p$ period-$p$ singlet crystals as ground states in the magnetization sector with one down spin per cell of $p$ sites. Four results are
proved. (a) At every rank and every ring size the $p$ crystals are the entire kernel in that sector, at rank two by the theorem of Caspers, Emmett and Magnus. The proof from rank three on is uniform in $p$ and runs through placement identities, a window induction, and a count on the cubes of the crystals. By spin-rotation symmetry the crystals then span the ground space of the full Hamiltonian in a magnetic field. (b) In that sector the gap above the
crystals is at least a constant depending on the rank only, explicit
from rank three on, at every ring size, and the sectors with fewer down spins have energy at
least a constant times the shortage, so that the magnetization plateau
has a width bounded below uniformly in the ring size at every rank. The proof charges every configuration outside the cubes to window rows along a weighted cascade and controls the cubes by a variance inequality. (c) At zero field, on the full Hilbert space, the gap above the entire kernel, macroscopically degenerate from rank three on, is bounded below uniformly in the ring size at every rank. The proof constructs a bounded oblique projection onto an open-chain kernel from the singlets nearest to a cut, and the largest nontrivial principal cosine between kernels of overlapping chains decays exponentially in the overlap. (d) At ranks $3$ and $4$, on rings of at least $8$ and $68$ cells, this gap is at least $1/2400$ and $1/32000$ by computer-assisted proof, every inequality certified in exact or bounded arithmetic. 
\end{abstract}

\section{Introduction}\label{sec:intro}
Exactly solvable points anchor the theory of frustrated magnetism. At
zero magnetization the paradigm is half a century old. The
Majumdar--Ghosh chain \cite{majumdar1969} has two singlet-pair ground
states, which Caspers, Emmett and Magnus \cite{caspers1984} proved to be
the only ground states of the periodic chain after van den Broek
\cite{vandenbroek1980} had proved that they are ground states at all, and
Klein \cite{klein1982} gave the general construction of projector
Hamiltonians with singlet-product ground spaces. At finite magnetization
exact plateau states are known in several families, localized magnons in
flat-band antiferromagnets, composite-spin constructions
\cite{chandra2006}, and the $p=3$ projector chain of Hida and Affleck
\cite{hida2005}, but completeness theorems, which state that the known
states exhaust the ground space, are rare. For the kagome
antiferromagnet at saturation, torus ground states beyond the loop-gas
count were found numerically \cite{schnack2020}, and the completeness of
the localized-magnon description is posed as an open question
\cite{honecker2020}. Linear independence of localized-magnon states is a
theorem \cite{schmidt2006}, exhaustion is not. For the sawtooth chain with ferromagnetic and antiferromagnetic couplings at its critical point, ground states beyond the independent localized magnons were found and a sector-by-sector degeneracy formula was conjectured and checked by exact diagonalization \cite{krivnov2014}. For the Hida--Affleck chain itself the
original paper constructs the three crystal ground states and studies the
model numerically. The closest relatives of the present family are the
SU($n$) multimer chains of Rachel and Greiter
\cite{greiter2007,rachel2008}, projector Hamiltonians on $n{+}1$ sites
whose $n$-mer crystals are ground states and whose completeness was
established numerically, and the period-$3$ exchange modulations studied by Hida \cite{hida2006}.

This paper proves exhaustion, and then a spectral gap, for an entire
family of models at once. The family is the finite-magnetization
continuation of the Klein program \cite{klein1982}. Rank $p$ is the
spin-$\tfrac12$ ring whose Hamiltonian projects every window of $p{+}1$
consecutive sites onto its maximal total spin, considered in the sector
with one down spin per $p$ sites. Rank $2$ is the Majumdar--Ghosh chain
at $S^z=0$, rank $3$ is the Hida--Affleck chain at magnetization
$\tfrac16$ per site, and every rank $p$ carries $p$ period-$p$ singlet
crystals, one singlet resting on a background of aligned spins per unit
cell. Theorem \ref{thm:exhaustion} states that for every $p\ge3$ and
every ring size these crystals are the entire in-sector kernel, and with
\cite{caspers1984} at $p=2$ the family is exhausted at every rank. The
proof (Section \ref{sec:exhaustion}) is uniform in $p$. It converts
kernel membership into a family of equal-weight placement identities,
the constraint dictionary, characterizes the crystal support by a cyclic
gap alphabet with an alternation rule, shows that every other support
configuration contains one universal motif, removes the motif by a
window-arithmetic induction, and solves the surviving linear system on the cubes of the crystals. A short corollary turns the
in-sector statement into a full-space one: the kernel is empty in every
sector with fewer down spins, so below a field whose threshold the
second result bounds below uniformly in the ring size the crystals span the ground space of the full Hamiltonian (Section \ref{sec:field}).

 Recent preprints construct frustration-free projector parents with
characterized local kernels at zero field, Klein-type parents
\cite{borutta2026} and the chiral color-ice family of Kr\'anitz, Iqbal
and Penc \cite{kranitz2026}, with lower bounds on the lattice kernel and
no completeness statement in a fixed magnetization sector.

The second result (Section \ref{sec:sectorgap}) is the spectral gap in
the sector of the crystals. The gap above the crystal multiplet is at
least $1/\Gamma_p$, with $\Gamma_p$ an explicit constant depending on the
rank only, at every rank $p\ge3$ and every ring size, and at least a
size-independent constant at rank $2$, and the sector with $k$
fewer down spins has energy at least $b_pk$, so that in a field below $b_p$, independent of the ring, the crystals span the ground space on the full space, with a uniform gap (Theorem \ref{thm:sectorgap}). The
proof is a quantitative form of the exhaustion proof. The energy of a
sector state is an exact sum of squared placement sums, every
configuration with a motif is charged to the window rows of all its
interior sites along a weighted cascade in which each shorter motif has
at most two parents, and the cubes of the crystals are controlled by a variance inequality of the cube Laplacian.

The third result (Section \ref{sec:fullgap}) is the spectral gap at zero
field on the full Hilbert space, above the entire kernel. From rank three on that kernel is macroscopic, since the aligned spins of a crystal may be flipped at no cost, and a gap above it is a statement in every magnetization sector at
once, which the cascade argument does not reach. Theorem
\ref{thm:fullgap} states that the gap is bounded below uniformly in the
ring size at every rank. The proof is the angle method of Fannes,
Nachtergaele and Werner \cite{fnw1992}, in which a ring is cut into
blocks and the gap follows from the principal angles between the kernels
of overlapping open chains, with a new ingredient that supplies the
angles at every rank without computation. In a triangular basis of
singlet-decorated words every open-chain kernel is a coordinate
subspace, and the constraints that cross a cut are enforced by a bounded
operator built from the singlets nearest to the cut. This operator is an
oblique projection onto the kernel of the chain on one side of the cut
which maps the kernel on the other side into the common kernel, and its
norm bounds the smallest principal angle away from zero uniformly in all lengths, once the common kernel is removed. Nesting the construction along the overlap makes the cosine of that angle decay exponentially in the overlap length. The constants are poor and
are not the point of the theorem.

The fourth result (Section \ref{sec:certificates}) is quantitative. At
rank $3$ the zero-field gap is at least $1/2400$ for at least $8$ cells
and at rank $4$ at least $1/32000$ for at least $68$ cells (Theorem
\ref{thm:gap34}). The proof is the same angle method with a weighted
cycle in place of a lattice coordination number, in the form used for
the AKLT models by Abdul-Rahman, Lemm, Lucia, Nachtergaele and Young
\cite{abdulrahman2020} and by Pomata and Wei \cite{pomata2019,pomata2020}, and it
rests on finitely many overlap constants on chains of $15$ and $20$
sites, computed in a noncrossing singlet-diagram basis and certified in
exact integer arithmetic at rank $3$ and at rank $4$ in exact arithmetic
wherever the matrix width allows and in floating-point arithmetic with
an a priori error bound otherwise.

A companion paper
\cite{liu2026twist} studies the determinant of the twist operator over
the crystal multiplet, whose phase is an inversion-protected invariant of
the plateau, and the transition that this invariant forces along every
symmetric deformation from a classical partner. The present paper
contains the mathematics on which that study rests and nothing of the
invariant itself.

\section{The Klein-projector chain at rank $p$}\label{sec:model}
\begin{definition}[Model and sector]\label{def:model}
Fix integers $p\ge2$ and $\Nc\ge2$ and set $L=p\Nc$. On the ring of $L$
spin-$\tfrac12$ sites (indices in $\Zl$) let $P_i$ denote the orthogonal
projector of the $p{+}1$ consecutive sites $i,i{+}1,\dots,i{+}p$ onto
their maximal total spin $\tfrac{p+1}{2}$, and
\begin{equation}\label{eq:H}
H_p \;=\; \sum_{i=0}^{L-1} P_i .
\end{equation}
$H_p$ is a sum of projectors, hence positive semidefinite. It conserves
$S^z_{\rm tot}$ and commutes with the translation $T$ and with the reflection $I$, $j\mapsto L-1-j$. We work in the sector with exactly $\Nc$
down spins, $S^z_{\rm tot}=\tfrac{L}{2}-\Nc$, that is magnetization
$\tfrac{p-2}{2p}$ per site, and call it the designated sector.
\end{definition}

\begin{definition}[Crystals]\label{def:crystals}
For $t=0,\dots,p-1$ the crystal $|c_t\rangle$ places one
nearest-neighbor singlet per unit cell at positions
$(pj+t,\,pj+t+1)$, all other spins up:
\begin{equation}\label{eq:crystal}
|c_t\rangle=\bigotimes_{j=0}^{\Nc-1}
|s\rangle_{pj+t,\,pj+t+1}\otimes|\up\cdots\up\rangle_{\rm rest},
\qquad
|s\rangle_{a,b}=\tfrac{1}{\sqrt2}\bigl(|\dn_a\up_b\rangle-
|\up_a\dn_b\rangle\bigr),
\end{equation}
with all positions read mod $L$. Each $|c_t\rangle$ lies in the designated
sector and is normalized.
\end{definition}

\begin{lemma}[Annihilation, every $p\ge2$]\label{lem:annihilation}
$H_p|c_t\rangle=0$ for every $t$.
\end{lemma}
\begin{proof}
Any $p{+}1$ consecutive sites contain one complete singlet pair of
$|c_t\rangle$. Among any $p$ consecutive integers exactly one is
congruent to $t$ mod $p$, and its partner site stays inside the window
because the window extends one site further. A window containing a
spin-$0$ pair has total spin at most $\tfrac{p-1}{2}<\tfrac{p+1}{2}$, so
every $P_i$ annihilates $|c_t\rangle$.
\end{proof}

\paragraph{Spectra at small sizes.}
Throughout, $E_1(p,\Nc)$ denotes the smallest positive eigenvalue of
$H_p$ in the designated sector, the in-sector gap above the crystal
kernel. Independently of the analytic proof, the in-sector kernel was
computed by dense diagonalization of \eqref{eq:H}. At all ten tested
ranks and sizes the kernel has
dimension $p$ and coincides with the crystal span to machine precision
(Table \ref{tab:small}).
\begin{table}[t]
\centering\small
\caption{In-sector kernel and gap at small sizes. The last column is the
largest principal angle, in radians, between the computed kernel and the
crystal span.}
\label{tab:small}
\begin{tabular}{lccc}
\toprule
$(p,\Nc)$ & sector dimension & $E_1(p,\Nc)$ & kernel against crystal span\\
\midrule
$(3,2)$ & 15 & 0.41667 & $\le2\times10^{-15}$\\
$(3,3)$ & 84 & 0.20298 & $\le5\times10^{-15}$\\
$(3,4)$ & 495 & 0.15447 & $\le2\times10^{-14}$\\
$(3,5)$ & 3003 & 0.13273 & $\le1\times10^{-14}$\\
$(4,2)$ & 28 & 0.27434 & $\le2\times10^{-14}$\\
$(4,3)$ & 220 & 0.12894 & $\le7\times10^{-15}$\\
$(5,2)$ & 45 & 0.19719 & $\le3\times10^{-14}$\\
$(5,3)$ & 455 & 0.10094 & $\le1\times10^{-14}$\\
$(6,2)$ & 66 & 0.14946 & $\le6\times10^{-14}$\\
$(7,2)$ & 91 & 0.11754 & $\le2\times10^{-14}$\\
\bottomrule
\end{tabular}
\end{table}

\section{The exhaustion theorem}\label{sec:exhaustion}
\begin{theorem}[In-sector exhaustion, every rank]\label{thm:exhaustion}
For every $p\ge3$ and every $\Nc\ge2$, the kernel of $H_p$ restricted to
the sector with exactly $\Nc$ down spins has dimension $p$ and is
spanned by the crystals $|c_0\rangle,\dots,|c_{p-1}\rangle$ of
\eqref{eq:crystal}.
\end{theorem}

For $p=2$ the statement, in the stronger full-space form, is the theorem
of Caspers, Emmett and Magnus \cite{caspers1984}: the two singlet-pair
states are the only ground states of the periodic Majumdar--Ghosh chain.
Their proof proceeds through the condition that every three consecutive
spins carry total spin $\tfrac12$, the $p=2$ ancestor of the dictionary
below. Every step of the proof is uniform in $p\ge3$ and $\Nc\ge2$, and the
places where $p\ge3$ enters are collected in Section
\ref{sec:assembly}.

\subsection{The constraint dictionary}\label{sec:dictionary}
Computational basis states of the sector are identified with their
down-spin position sets $x\subset\Zl$, $|x|=\Nc$, and a sector state is
$\psi=\sum_x a(x)|x\rangle$. For a window $W_i=\{i,\dots,i+p\}$ and a
state $x$ write $k_i(x)=|x\cap W_i|$.

\begin{lemma}[Dictionary]\label{lem:dictionary}
$\psi\in\ker H_p$ if and only if for every window $W_i$ and every
exterior datum $(E,k)$, with $E$ a set of down positions disjoint from
$W_i$ and $k=\Nc-|E|\ge0$ the number of downs to place inside, the
equal-weight placement sum vanishes:
\begin{equation}\label{eq:dict}
\sum_{S\subset W_i,\ |S|=k} a(E\cup S)\;=\;0.
\end{equation} Each identity \eqref{eq:dict}, indexed by the window $W_i$ and the exterior datum $(E,k)$, is called a row of the dictionary, or a window row.
\end{lemma}
\begin{proof}
The $p{+}1$ spins of $W_i$ carry total spin $\tfrac{p+1}{2}$ on a single
multiplet spanned by the Dicke states $|D_k\rangle$, $k=0,\dots,p{+}1$,
the normalized equal-amplitude sums of all placements of $k$ downs in
the window. Hence $P_i=\sum_k |D_k\rangle\langle D_k|\otimes
\mathbf{1}_{\rm ext}$, and for each exterior configuration $E$ the
coefficient of $|D_k\rangle\otimes|E\rangle$ in $\psi$ is
$\binom{p+1}{k}^{-1/2}\sum_{|S|=k}a(E\cup S)$. Thus $P_i\psi=0$ for all
$i$ if and only if every such coefficient vanishes, which is the family
\eqref{eq:dict}. Since $H_p$ is a sum of positive semidefinite
projectors, $\ker H_p=\bigcap_i\ker P_i$.
\end{proof}

\subsection{Support reduction}\label{sec:support}
For $x$ with $|x|=\Nc$ list the cyclic down-to-down gaps
$(g_1,\dots,g_{\Nc})$, $\sum g_i=L$.

\begin{lemma}[Long gaps]\label{lem:longgap}
If some gap of $x$ satisfies $g\ge p+2$, then $a(x)=0$ for every kernel
state.
\end{lemma}
\begin{proof}
A gap $g\ge p+2$ contains at least $p+1$ consecutive up sites, hence a
window $W$ with $k(x)=0$. The instance of \eqref{eq:dict} for
$(W,E=x,k=0)$ has exactly one term, namely $a(x)$.
\end{proof}

\begin{definition}
The support is the set of $x$ with all gaps $\le p+1$. All subsequent
statements concern amplitudes on the support.
\end{definition}

\subsection{Crystal expansion, the union, and independence}
\label{sec:crystals}
\begin{lemma}[Expansion and membership]\label{lem:expansion}
Expanding each singlet,
\begin{equation}\label{eq:expansion}
|c_t\rangle=2^{-\Nc/2}\sum_{\chi\in\{0,1\}^{\Nc}}
(-1)^{|\chi|}\,|x_t(\chi)\rangle,\qquad
x_t(\chi)=\{\,pj+t+\chi_j \bmod L:\ j=0,\dots,\Nc-1\,\},
\end{equation}
where $|\chi|=\sum_j\chi_j$. Consequently the support of $|c_t\rangle$ is the set $\{x_t(\chi):\chi\in\{0,1\}^{\Nc}\}$, which, with the edges of $\{0,1\}^{\Nc}$, we call cube $t$. A word $\chi$ is mixed when it is neither $0\cdots0$ nor $1\cdots1$, and so is the configuration $x_t(\chi)$. An edge of the cube with both endpoints mixed is a mixed edge. The consecutive gaps of the configurations of cube $t$ are
$p+\chi_{j+1}-\chi_j\in\{p-1,p,p+1\}$ with the non-$p$ gaps alternating
cyclically. Conversely, a configuration lies in some crystal's support
if and only if its gaps lie in $\{p-1,p,p+1\}$ and, cyclically and
skipping the $p$'s, the $(p{-}1)$'s and $(p{+}1)$'s alternate. We call
these configurations the union of the crystal supports. A union
configuration occupying two residues mod $p$ lies in exactly one
crystal's support. The single-residue configurations are the lattices
$\lambda_t=x_t(0\cdots0)=x_{t-1}(1\cdots1)$, shared by exactly the two
crystals $t$ and $t-1$.
\end{lemma}
\begin{proof}
The expansion and the gap computation are immediate. For the converse
and the uniqueness, take gaps in $\{p-1,p,p+1\}$ with alternating non-$p$
gaps and walk the ring from any down. Each gap advances the running
residue mod $p$ by $g-p\in\{-1,0,+1\}$. Because the nonzero steps
alternate in sign, the partial sums oscillate between two neighboring
levels, so the downs occupy exactly two adjacent residues $t,t+1$, or a
single residue $t$ when all gaps equal $p$. Indexing the downs
cyclically, the $j$-th down sits at $pj+t+\chi_j$ with
$\chi_j\in\{0,1\}$, and ring closure is consistent because the
deviations sum to zero. The configuration is $x_t(\chi)$. If both
residues $t,t+1$ are present, no crystal $t'\ne t$ can hold the
configuration, since $\{t,t+1\}=\{t',t'+1\}$ as residue sets forces
$t'=t$ for $p\ge3$. Single-residue configurations are the lattices,
lying in crystals $t$ and $t-1$ only.
\end{proof}

\begin{lemma}[Independence]\label{lem:independence}
The $p$ crystals are linearly independent for every $p\ge3$, $\Nc\ge2$.
\end{lemma}
\begin{proof}
Each $|c_t\rangle$ assigns nonzero amplitude to a mixed configuration $x_t(\chi)$, for instance $\chi=e_1$, which
exists since $\Nc\ge2$. By the uniqueness statement of Lemma
\ref{lem:expansion} such a configuration lies in no other crystal's
support, so a vanishing linear combination, evaluated there, forces the
coefficient of $|c_t\rangle$ to vanish.
\end{proof}

\subsection{Characterization of the union on the support}
\label{sec:motif}
Write $d_i=g_i-p\in\{-(p-1),\dots,+1\}$ for a support configuration,
$\sum_i d_i=0$. The cyclic subword of nonzero deviations is the reduced
word, with $r$ entries $+1$ and $s$ negative entries. The motif is a
cyclic gap segment $(p{+}1,p^m,p{+}1)$, $m\ge0$, equivalently two $+1$
entries cyclically adjacent in the reduced word. A motif requires two
distinct $+1$ positions, since a cyclic subword uses each position at
most once.

\begin{proposition}[Characterization]\label{prop:characterization}
A support configuration is in the union if and only if it contains no
motif.
\end{proposition}
\begin{proof}
Only if: under the union form the non-$p$ gaps alternate, so between
any two cyclically consecutive $(p{+}1)$'s there is a $(p{-}1)$, and
there is no motif. If $r\le1$ there are not two $+1$ positions.

If: suppose no two $+1$'s are cyclically adjacent in the reduced word.
If $r=0$ then, since any negative would make the sum negative, there are
none, all gaps equal $p$, and the configuration is a lattice, which is
in the union. If $r\ge1$, the $+1$ entries cut the reduced word into $r$
cyclic blocks, each containing at least one negative. For $r\ge2$ this
holds because no two $+1$'s are adjacent, and for $r=1$ because the
deviations sum to zero, so the reduced word cannot be the single letter
$+1$. The total negative magnitude equals the total positive magnitude
$r$, and each negative has magnitude at least $1$. With at least one
negative in each of the $r$ blocks this forces exactly one negative per
block, of magnitude exactly $1$. So the reduced word strictly alternates
$+1,-1$, and all gaps lie in $\{p-1,p,p+1\}$, which is the union form of
Lemma \ref{lem:expansion}.
\end{proof}

\begin{corollary}\label{cor:nonunion}
Every support configuration not in the union contains a motif. In
particular any support configuration with a gap $\le p-2$ contains a
motif, since a negative of magnitude at least $2$ violates the
conclusion of the proof above, and any $\{p-1,p,p+1\}$ configuration
violating alternation does too. There is no separate small-gap case at
any rank.
\end{corollary}

\begin{remark}[$\Nc=2$]\label{rem:nc2}
At $\Nc=2$ the gap word has two letters summing to $2p$, so a support
configuration has gaps $\{d,2p-d\}$ with both $\le p+1$, that is
$d\in\{p-1,p,p+1\}$. Every $\Nc=2$ support configuration is in the
union, and no motif exists at $\Nc=2$, since the two $+1$ letters of a
motif would already sum the word to $2p+2$. Sections
\ref{sec:cascade} to \ref{sec:count3} are therefore needed only for
$\Nc\ge3$. The two-cell case is treated by a complete row inventory in
Appendix \ref{app:nc2}, whose result is recorded as Proposition
\ref{prop:count2} below.
\end{remark}

\subsection{The cascade}\label{sec:cascade}
\begin{lemma}[Cascade]\label{lem:cascade}
Let $p\ge3$. Every support configuration that contains a motif has
amplitude zero in every kernel state.
\end{lemma}
\begin{proof}
Strong induction on $m$.

Proper arc. The motif spans $m+2$ gaps with sum $(m{+}2)p+2$. If it used
all $\Nc$ gaps the sum would be $L+2\ne L$, so the motif is a proper
segment: its bounding downs are distinct sites
$u,a_1,\dots,a_{m+1},v$ with gaps $u\to a_1=p{+}1$, $a_i\to a_{i+1}=p$,
$a_{m+1}\to v=p{+}1$, and the open arc $(u,v)$ contains no downs other
than $a_1,\dots,a_{m+1}$.

Base $m=0$. Downs $u,a_1,v$ with $v-u=2p+2$. Choose the window
$W=[a_1-1,\,a_1+p-1]$. It lies inside $(u,v)$ and contains no down but
$a_1$, so it gives a $k=1$ row with exterior $E=x\setminus\{a_1\}$. A
placement $q\in W$ produces gaps $q-u$ and $v-q$. By Lemma
\ref{lem:longgap} the term vanishes unless $q-u\le p+1$, that is $q\le a_1$,
and $v-q\le p+1$, that is $q\ge a_1$. The row has the single surviving
term $a(x)$, so $a(x)=0$.

Base $m=1$. Downs $u,a_1,a_2=a_1+p,v=a_2+p+1$. Take
$W=[a_1,a_1+p]=[a_1,a_2]$, a $k=2$ row since $u,v$ lie outside $W$. A
placement pair $(q,q')$ in $W$, $q<q'$, needs $q-u\le p+1$, that is
$q\le a_1$, so $q=a_1$, the window start, and $v-q'\le p+1$, that is
$q'\ge a_2$, so $q'=a_2$, the window end. The internal gap $q'-q=p$
survives. The row has the single surviving term $a(x)$, so $a(x)=0$.

Step $m\ge2$. Pick an interior mover $a_i$, $2\le i\le m$, which exists
since $m\ge2$. Both its neighbors $a_{i-1},a_{i+1}$ lie at distance
exactly $p$. Choose $W=[a_i-1,\,a_i+p-1]$, inside the open interval
$(a_{i-1},a_{i+1})$, containing no down but $a_i$, a $k=1$ row. A
placement $q$ needs $q-a_{i-1}\le p+1$, that is $q\le a_i+1$, and
$a_{i+1}-q\le p+1$, that is $q\ge a_i-1$. The surviving placements are
exactly $\{a_i-1,\,a_i,\,a_i+1\}$, all inside $W$. The row is
$a(x_-)+a(x)+a(x_+)=0$, where $x_-$ moves $a_i$ to $a_i-1$ and $x_+$
moves $a_i$ to $a_i+1$. In $x_-$ the gaps $(g_{i-1},g_i)=(p,p)$ become
$(p-1,p+1)$, and the segment from the successor gap of $a_i-1$ onward
reads $(p{+}1,p^{\,m-i},p{+}1)$, a motif with parameter $m-i\le m-2$. In
$x_+$ the gaps become $(p+1,p-1)$, and the segment ending there reads
$(p{+}1,p^{\,i-2},p{+}1)$, parameter $i-2\le m-2$. Both $x_-$ and $x_+$
are support configurations, since all gaps stay $\le p+1$ and no two
downs collide, the moved down $a_i-1$ sitting at distance $p-1\ge1$ from
$a_{i-1}$ and $a_i+1$ likewise from $a_{i+1}$. Both contain strictly
shorter motifs, so by the induction hypothesis $a(x_-)=a(x_+)=0$. Hence
$a(x)=0$.
\end{proof}

\begin{corollary}[Support collapse]\label{cor:collapse}
In every kernel state, every amplitude off the union vanishes:
off-support by Lemma \ref{lem:longgap}, on-support non-union by
Corollary \ref{cor:nonunion} and Lemma \ref{lem:cascade}.
\end{corollary}

\subsection{Toggle and fan relations on the union}\label{sec:togglefan}
Fix a kernel state. By Corollary \ref{cor:collapse} only union
amplitudes survive. Cell $j\in\mathbb{Z}_{\Nc}$ of the union
configuration $x_t(\chi)$ is its $j$-th down, at position $pj+t+\chi_j$,
and the residue of a down is its position mod $p$. Write $a_t(\chi)=a(x_t(\chi))$. The mixed words $1\le|\chi|\le\Nc-1$ of cube $t$ are all its vertices except the two glued corners $\chi=0\cdots0$ and
$\chi=1\cdots1$, which are the lattices $\lambda_t$ and $\lambda_{t+1}$.

\begin{lemma}[Toggle, $p\ge3$]\label{lem:toggle}
Let $x=x_t(\chi)$, $y=x_t(\chi+e_c)$ with $\chi_c=0$, and suppose both
$\chi$ and $\chi+e_c$ are mixed. This hypothesis is satisfiable only for $\Nc\ge3$, since at $\Nc=2$ every edge of the cube touches a corner. Then $a(x)+a(y)=0$.
\end{lemma}
\begin{proof}
Let $s=pc+t$. Cell $(c{-}1)$'s down sits at $s-p+\chi_{c-1}$ and cell
$(c{+}1)$'s at $s+p+\chi_{c+1}$. Each window below is an interval
through $s$ avoiding both neighbors' downs, hence contained in the open
cyclic arc between them through $s$, an arc holding no other cell's
down. So the windows give $k=1$ rows in the mover $q$, cell $c$'s down.
The two gaps $q$ controls are $\mathrm{left}=p+(q-s)-\chi_{c-1}$ and
$\mathrm{right}=p+\chi_{c+1}-(q-s)$, and a term vanishes by Lemma
\ref{lem:longgap} exactly when either exceeds $p+1$.

Case $\chi_{c+1}=1$. Take $W=[s,s+p]$. It avoids cell $(c{-}1)$'s down,
which is $\le s-p+1<s$, and cell $(c{+}1)$'s at $s+p+1>s+p$. Offsets
$j=q-s$ run over $[0,p]$, $\mathrm{right}=p+1-j$ survives for every $j$, and
$\mathrm{left}$ removes $j\ge2+\chi_{c-1}$. If $\chi_{c-1}=0$ the surviving
offsets are $j\in\{0,1\}$ and the row is $a(x)+a(y)=0$. If
$\chi_{c-1}=1$ the surviving offsets are $j\in\{0,1,2\}$. The $j=2$ term $z$
has cell $c$ at residue $t+2$, with left gap $p+1$ and right gap $p-1$,
a support configuration. If some cell $c'\notin\{c-1,c,c+1\}$ has
$\chi_{c'}=0$, then cells $c',c{+}1,c$ carry the residues $t,t{+}1,t{+}2$,
three distinct residues since $p\ge3$, while every crystal support
occupies only the two residues of one adjacent pair, so $z$ is non-union
and $a(z)=0$ by Corollary \ref{cor:collapse}. Otherwise every cell other
than $c$ has $\chi=1$, making $\chi+e_c$ the all-$1$ corner, not mixed, which the hypothesis excludes. The row is $a(x)+a(y)+0=0$.

Case $\chi_{c+1}=0$. Take $W=[s-1,\,s+p-1]$. It avoids cell $(c{+}1)$'s
down at $s+p$, and cell $(c{-}1)$'s down, which is $\le s-p+1\le s-2$
for $p\ge3$. Offsets $j=q-s$ run over $[-1,p-1]$, $\mathrm{right}=p-j$
survives for every $j$, and $\mathrm{left}$ removes $j\ge2+\chi_{c-1}$. If
$\chi_{c-1}=0$ the surviving offsets are $j\in\{-1,0,1\}$. The $j=-1$ term
$z'$ has cell $c$ at residue $t-1$, with left gap $p-1$ and right gap
$p+1$, a support configuration. If some cell $c'\notin\{c-1,c,c+1\}$ has
$\chi_{c'}=1$, then cells $c,c{+}1,c'$ carry the residues $t{-}1,t,t{+}1$,
three distinct residues, both neighbors $c{-}1$ and $c{+}1$ sitting at
residue $t$ here, so $z'$ is non-union and $a(z')=0$. Otherwise every
cell other than $c$ has $\chi=0$, making $\chi$ the all-$0$ corner, not mixed, which the hypothesis excludes. The row is $0+a(x)+a(y)=0$. If
$\chi_{c-1}=1$ the surviving offsets are $j\in\{-1,0,1,2\}$ and both extra
terms appear. For $z'$ ($j=-1$) the cells $c,c{+}1,c{-}1$ carry the
residues $t{-}1,t,t{+}1$, three distinct residues, so $z'$ is non-union
and $a(z')=0$. For $z$ ($j=2$) the gap to cell $(c{+}1)$'s down at $s+p$
is $(s+p)-(s+2)=p-2$, outside the union alphabet $\{p-1,p,p+1\}$, and
$p-2\ge1$ since $p\ge3$, so $z$ is a support configuration with a motif
by Corollary \ref{cor:nonunion} and $a(z)=0$. Equivalently, $z$ uses the
three residues $t$ (cell $c{+}1$), $t{+}1$ (cell $c{-}1$) and $t{+}2$
(cell $c$). The row is $0+a(x)+a(y)+0=0$.

In every case $a(x)+a(y)=0$. At $p=3$ every step above is unchanged,
the offsets $t\pm1,t+2$ staying inside the $p$-site cell and the $p-2=1$
gap being a legal support gap. At $p=2$ the window-avoidance arithmetic
fails, and $p=2$ is outside the scope of the theorem.
\end{proof}

\begin{lemma}[Fan]\label{lem:fan}
At a lattice $\lambda_t$ (downs at $h_j=pj+t$ for all $j$), fix a cell
$c$ and let $h=pc+t$. Then
\begin{equation}\label{eq:fan}
a\bigl(x_{t-1}(1\cdots1-e_c)\bigr)+a(\lambda_t)+
a\bigl(x_t(e_c)\bigr)=0 .
\end{equation}
\end{lemma}
\begin{proof}
Both neighbors of $h$ are at distance exactly $p$. At $\Nc=2$ they are
the same down, at distance $p$ both ways, and the argument is unchanged.
Take $W=[h-1,\,h+p-1]$, inside the open interval $(h-p,h+p)$, which
contains no other down, a $k=1$ row. As in the step of Lemma
\ref{lem:cascade}, the surviving placements are exactly $\{h-1,h,h+1\}$, all
in $W$. The placement $h$ is $\lambda_t$ itself. The placement $h+1$ puts
cell $c$ at residue $t+1$ and every other cell at residue $t$, which is
$x_t(e_c)$. The placement $h-1$ puts cell $c$ at residue $t-1=(t-1)+0$
and every other cell at $t=(t-1)+1$, which is $x_{t-1}(1\cdots1-e_c)$.
\end{proof}

\subsection{The count}\label{sec:count3}
\begin{lemma}[Connectivity of the mixed words, $\Nc\ge3$]\label{lem:connectivity}
The cube $\{0,1\}^{\Nc}$ restricted to the mixed words $1\le|\chi|\le\Nc-1$ is connected using only mixed edges.
\end{lemma}
\begin{proof}
Given mixed words $\chi\ne\chi'$, flip mismatched coordinates one at a
time, choosing a $0\to1$ flip whenever the current weight is $1$ and a
$1\to0$ flip whenever it is $\Nc-1$. This is possible while any mismatch
remains: at weight $1$, if some mismatched coordinate has $\chi=0$,
$\chi'=1$, flip it up, and otherwise the single $1$-coordinate of $\chi$
is mismatched and $\chi'$ would have weight $0$, not a mixed word. The
case of weight $\Nc-1$ is symmetric. Every intermediate weight stays in
$[1,\Nc-1]$ because the mixed words occupy at least two levels for $\Nc\ge3$.
\end{proof}

\begin{proposition}[Dimension count, $\Nc\ge3$]\label{prop:count3}
The in-sector kernel has dimension $p$.
\end{proposition}
\begin{proof}
A kernel state is determined by its union amplitudes (Corollary
\ref{cor:collapse}), the variables $a_t(\chi)$ on the $p$ cubes, glued
at corners by $x_t(1\cdots1)=x_{t+1}(0\cdots0)=\lambda_{t+1}$, where mixed $\chi$ belong to exactly one cube (Lemma
\ref{lem:expansion}). On the mixed words of each cube, Lemma \ref{lem:toggle} gives $a(\chi)+a(\chi+e_c)=0$ across every mixed edge. Setting
$f(\chi)=a_t(\chi)(-1)^{|\chi|}$, $f$ is constant across mixed edges, and the mixed words are connected (Lemma \ref{lem:connectivity}), so
\[
a_t(\chi)=\varepsilon_t\,(-1)^{|\chi|}\quad\text{for mixed }\chi,
\]
one free constant per cube. Write $\Lambda_t=a(\lambda_t)$. Lemma
\ref{lem:fan} at lattice $t$, for any cell $c$, reads
$\varepsilon_{t-1}(-1)^{\Nc-1}+\Lambda_t+\varepsilon_t(-1)^1=0$, that is
\[
\Lambda_t=\varepsilon_t+(-1)^{\Nc}\varepsilon_{t-1},
\]
the same equation from every cell. So every kernel state is determined
by $(\varepsilon_0,\dots,\varepsilon_{p-1})$ and $\dim\le p$. Conversely
the $p$ crystals are kernel states (Lemma \ref{lem:annihilation}),
linearly independent (Lemma \ref{lem:independence}), so $\dim\ge p$.
Hence $\dim=p$ and the crystals span.
\end{proof}

\begin{proposition}[Dimension count, $\Nc=2$]\label{prop:count2}
At $\Nc=2$ the in-sector kernel has dimension $p$.
\end{proposition}
\begin{proof}
By Lemma \ref{lem:longgap} and Remark \ref{rem:nc2} a kernel state is
determined by its union amplitudes, the $p$ lattice amplitudes
$\Lambda_b=a(\{b,b{+}p\})$ and the $2p$ near-pair amplitudes
$\mu_b=a(\{b,b{+}p{-}1\})$, $b\in\mathbb{Z}_{2p}$. The complete inventory
of dictionary rows (Appendix \ref{app:nc2}) consists of the $2p$ rows
$\mu_e+\Lambda_e+\mu_{e+p+1}=0$ from windows with one exterior down and
the $2p$ rows $\mu_w+\Lambda_w+\mu_{w+1}=0$ from windows containing both
downs. Subtracting the second from the first gives $\mu_{b+p}=\mu_b$ for
all $b$, after which the system collapses to the $p$ relations
$m_t+\Lambda_t+m_{t+1}=0$ with $m_t=\mu_t$ read mod $p$, which determine
$\Lambda$ from the $p$ free values $m_t$. So $\dim\le p$, and the
crystals realize this bound.
\end{proof}

\subsection{Assembly and scope}\label{sec:assembly}
\begin{proof}[Proof of Theorem \ref{thm:exhaustion}]
Lemma \ref{lem:dictionary} converts kernel membership to the row system
\eqref{eq:dict}. Lemma \ref{lem:longgap} and Lemma \ref{lem:cascade},
through Corollary \ref{cor:nonunion}, remove every non-union amplitude.
On the union, Proposition \ref{prop:count3} for $\Nc\ge3$ and
Proposition \ref{prop:count2} for $\Nc=2$ give $\dim\le p$, and Lemmas
\ref{lem:annihilation} and \ref{lem:independence} give $\dim\ge p$ with
the crystal span.
\end{proof}

The hypothesis $p\ge3$ enters in three places. The window
avoidance in Lemma \ref{lem:toggle}, case $\chi_{c+1}=0$, where
$[s-1,s+p-1]$ avoids cell $(c{-}1)$'s down because $s-p+1\le s-2$. The
gap $p-2\ge1$ of the extra term in the same lemma, which at $p=2$ would
be a collision with the next down. And the distinctness of three
residues in Lemmas \ref{lem:expansion}, \ref{lem:independence} and
\ref{lem:toggle}, which fails at $p=2$ where both cubes carry the
residue set $\{0,1\}$. Appendix \ref{app:verification} records the computer verification of
every lemma instance at the ranks and sizes where an exhaustive check is
feasible.

\section{Uniqueness in a field and the plateau}\label{sec:field}
\begin{corollary}[Full-space uniqueness in a field]\label{cor:field}
For every $p\ge2$ and $\Nc\ge2$ the kernel of $H_p$ is empty in every
sector with fewer than $\Nc$ down spins. Consequently there is
$h_c(p,\Nc)>0$ such that for $0<h<h_c$ the $p$ crystals span the ground space of $H_p-hS^z_{\rm tot}$ on the full Hilbert space.
Moreover $h_c(p,\Nc)\ge b_p>0$ with $b_p$ the constant of Theorem
\ref{thm:sectorgap}, independent of $\Nc$.
\end{corollary}
\begin{proof}
$H_p$ commutes with the total spin, so its kernel is a direct sum of
spin multiplets, and every crystal is a highest-weight state with
$S=S^z=\tfrac L2-\Nc$. Let $\psi$ be a kernel state with $S^z=m>\tfrac L2-\Nc$ and let $\psi_S$ be a nonzero component of total spin $S\ge m$, again a kernel state. Then $(S^-)^{j}\psi_S$ with
$j=m-(\tfrac L2-\Nc)\ge1$ is a kernel state in the designated sector of
total spin $S>\tfrac L2-\Nc$, so it vanishes by Theorem
\ref{thm:exhaustion} (and by \cite{caspers1984} at $p=2$), since every
crystal has total spin $\tfrac L2-\Nc$. But $(S^-)^j\psi_S=0$ requires
$m-j<-S$, that is $\tfrac L2-\Nc<-S$, impossible. Hence $\psi=0$. The
field term lowers the energy of a state by $hS^z$, kernel states with
$S^z=\tfrac L2-\Nc$ reach $-h(\tfrac L2-\Nc)$, kernel states with smaller
$S^z$ stay above, a normalized state of the designated sector orthogonal to the kernel has energy at least $E_1(p,\Nc)-h(\tfrac L2-\Nc)$ by Theorem \ref{thm:exhaustion}, every state in a sector with more down spins has energy at least $-hS^z>-h(\tfrac L2-\Nc)$ by positivity of $H_p$, and every normalized state in the sector with $\Nc-k$ down spins, which holds no kernel state, has energy at least $E_1'-h(\tfrac L2-\Nc+k)$ with $E_1'>0$ the smallest eigenvalue of $H_p$ there, which exceeds $-h(\tfrac L2-\Nc)$ for $h<E_1'/k$. Take $h_c$ as the minimum over the finitely many sectors. Then for $0<h<h_c$ a state attains the ground energy only if its component orthogonal to the crystal span vanishes. The uniform bound is part (iii) of Theorem
\ref{thm:sectorgap}.
\end{proof}
The kernel extends over the sectors between the designated one and
its spin-reversed image at $L-\Nc$ down spins and is larger there, since
the free spins of a crystal may be flipped at no cost, as Hida and Affleck
note at rank $3$: fixing the singlets of one crystal and freeing its
$(p-2)\Nc$ remaining spins gives $2^{(p-2)\Nc}$ kernel states from one
crystal alone, and the kernel there is larger still (Section
\ref{sec:sectors}). These product states are not linearly independent at
$p\ge4$. The designated sector is the top of the kernel and
its spin-reversed image the bottom.

\paragraph{The field threshold on finite rings.}
Writing $E_{\min}(n)$ for the lowest energy of $H_p$ in the sector with
$n$ down spins, the threshold is
$h_c=\min_{k\ge1}E_{\min}(\Nc-k)/k$. In the sectors with more down spins
than $\Nc$ the field alone raises every state above the crystal energy,
$H_p$ being positive semidefinite, and the sectors with fewer down spins
hold no kernel state, so the competition is between the crystals and the
lowest states of the sectors with fewer down spins. At every one of the
$36$ computed sizes, ranks $2$ to $7$ and rings up to $36$ sites, the
minimum is attained at $k=1$, so $h_c=E_{\min}(\Nc-1)$ is the gap to the
lowest state with one down spin fewer than the crystals, the magnon gap
above the plateau at magnetization $(p-2)/p$ of saturation. At rank $2$
the identity $H_2=\tfrac43H_{\rm MG}+L/2$, with
$H_{\rm MG}=\sum_j(\mathbf S_j\cdot\mathbf S_{j+1}+\tfrac12\mathbf S_j\cdot
\mathbf S_{j+2})$, makes $h_c$ four thirds of the triplet gap of the
Majumdar--Ghosh chain, and the values at $16$ to $22$ sites, $0.381$, $0.368$, $0.358$ and $0.351$, extrapolate in $1/L^2$ to $0.32$. At rank
$3$ the threshold is $0.49$ at $24$ sites and still falling. At ranks $4$ and $5$ the largest computed rings have seven and six cells, and at ranks $6$ and $7$ at most $p$ cells, where every
configuration with one down spin fewer still contains a window without
any down spin, so no estimate of the limit is made there. The computed
thresholds lie far above the bound $b_p$ of Theorem \ref{thm:sectorgap},
which is $1.5\times10^{-4}$ at rank $3$.

\section{The gap in the sector of the crystals, at every rank}\label{sec:sectorgap}
\begin{theorem}[Uniform in-sector gap and uniform plateau at every rank]
\label{thm:sectorgap}
Let $p\ge2$, $w=p+1$, $K=w(w-1)(2w+1)$, $\Gamma_p=(1+64w^2)(1+187K)+16w$
and $b_p=p/(187K+3)$.
\begin{itemize}
\item[(i)] For every $\Nc\ge2$, on the designated sector,
$H_p\ge\Delta_p(\Id-\Pi_{\mathcal C})$, with $\Pi_{\mathcal C}$ the
projector onto the crystal span, where $\Delta_p=1/\Gamma_p$ for $p\ge3$
and $\Delta_2=\gamma_2>0$ is the constant of Theorem \ref{thm:fullgap},
independent of $\Nc$. In particular
$E_1(p,\Nc)\ge\Delta_p$ for every $\Nc$.
\item[(ii)] For every $\Nc\ge2$ and $1\le k\le\Nc$, on the sector with
$\Nc-k$ down spins, $H_p\ge b_pk$.
\item[(iii)] For $0<h<b_p$ the crystals span the ground space of $H_p-hS^z_{\rm tot}$ on the full Hilbert space, with gap at least
$\min(\Delta_p,h,b_p-h)$, uniformly in $\Nc$.
\end{itemize}
\end{theorem}
\noindent Part (i) contains Theorem \ref{thm:exhaustion} as the case of
zero energy. Part (iii) bounds the threshold of Corollary \ref{cor:field}
below by $b_p$ at every size. The constants are
$\Gamma_3\approx2.1\times10^7$, $\Gamma_4\approx6.6\times10^7$ and
$b_3\approx1.5\times10^{-4}$, against in-sector gaps between $0.1$ and
$0.4$ at the sizes of Table \ref{tab:small}, so the content of the
theorem is the independence of the ring size and not the number.

The proof is a quantitative form of the exhaustion proof. There every
kernel amplitude off the union is shown to vanish by following one chain
of window rows. With a small energy in place of zero, one chain of rows
accumulates an error proportional to its length, which can grow with the
ring. The proof below uses every interior row of a motif at once and charges each shorter motif to at most two longer ones, so that
a weighted sum closes with a constant that depends on the rank only.

\subsection{Constants and plan}
Throughout, $p\ge2$, $w=p+1$ is the window length, $L=p\Nc$ with
$\Nc\ge2$, and $\mathcal H_n$ is the sector with exactly $n$ down spins
at arbitrary positions. $\mathcal C$ is the span of the $p$ crystals and
$\Pi_{\mathcal C}$ its orthogonal projector. The constants are
\begin{equation}\label{eq:sgconst}
\begin{gathered}
d=\binom w2,\qquad K=2d(1+2w)=w(w-1)(2w+1),\qquad A=1+187K,\\
\Gamma_p=(1+64w^2)A+16w,\qquad b_p=\frac{p}{187K+3}.
\end{gathered}
\end{equation}
Sections \ref{sec:sgrows} to \ref{sec:sgdeficit} prove (ii)
for every $p\ge2$, Sections \ref{sec:sgunion} to \ref{sec:sgtwocells}
prove (i) for $p\ge3$, and Section \ref{sec:sgfield} proves (iii). At
$p=2$ statement (i) follows from Theorem \ref{thm:fullgap}, whose proof
uses nothing of this section: on the designated sector the kernel is the
crystal span by \cite{caspers1984}, so the full-space gap $\gamma_2$
bounds $H_2$ below by $\gamma_2(\Id-\Pi_{\mathcal C})$ there.

\subsection{Window rows and the energy identity}\label{sec:sgrows}
Fix $1\le n\le\Nc$ and $\psi=\sum_{|x|=n}a(x)|x\rangle\in\mathcal H_n$,
not necessarily normalized, and write $\mathcal E=\langle\psi,H_p\psi\rangle$.
For a window $W$ of $w$ consecutive sites and a set $E\subset W^{c}$ of
down positions outside $W$, put $j=n-|E|$ and
\begin{equation}\label{eq:sgrow}
r(W,E)=\sum_{S\subset W,\ |S|=j}a(E\cup S),
\end{equation}
the placement sum of the dictionary, Lemma \ref{lem:dictionary}. In every sum over $E$ below only the sets with $0\le j\le w$ are included. Then
\begin{equation}\label{eq:sgenergy}
\mathcal E=\sum_{W}\sum_{E}\frac{|r(W,E)|^2}{\binom wj}.
\end{equation}
The projector $P_W$ onto spin $w/2$ of the window is the sum over $j$ of
the projectors onto the Dicke states $|D_j\rangle$, the normalized
equal-amplitude sums of the placements of $j$ down spins in $W$,
tensored with the identity outside. The component of $\psi$ along
$|D_j\rangle\otimes|E\rangle$ equals $\binom wj^{-1/2}r(W,E)$, and the
vectors $|D_j\rangle\otimes|E\rangle$ for distinct $E$ are orthonormal,
so $\langle\psi,P_W\psi\rangle=\sum_E|r(W,E)|^2/\binom wj$. Summing over
the $L$ windows gives \eqref{eq:sgenergy}. The window projectors need not
commute, and nothing about commutation is used.

List the cyclic down-to-down distances $g_1,\dots,g_n$ of a
configuration $x$, $\sum_ig_i=L$, with $g_1=L$ when $n=1$. A gap $g$
leaves $g-1$ consecutive empty sites, which contain $(g-p-1)_+$ windows
free of down spins. Each such window gives a row with $j=0$ and the
single term $a(x)$, and these rows are distinct. Hence, with
\begin{equation}\label{eq:sgD}
D(x)=\sum_i(g_i-p-1)_+ ,\qquad \sum_xD(x)|a(x)|^2\le\mathcal E .
\end{equation}
Call a gap long if $g\ge p+2$. $D(x)$ counts the empty windows of $x$
and is at least the number of its long gaps.

\subsection{Selected rows with discarded terms}\label{sec:sgbudget}
The rows used below have $j\in\{1,2\}$, and from each row some terms are
discarded. A discard is admissible if the discarded configuration
$y=E\cup S$ has a long gap one of whose two bounding down spins lies in
$W$. Let $R(W,E)$ denote the sum of the retained terms. For any family of
distinct rows with admissible discards,
\begin{equation}\label{eq:sgbudget}
\sum_{\text{selected}}|R(W,E)|^2\le K\mathcal E .
\end{equation}
Write $R=r-u$ with $u$ the discarded sum, so $|R|^2\le2|r|^2+2|u|^2$. A
row with $j\le2$ has at most $d=\binom w2$ terms, since $\binom w1=w\le d$
for $w\ge3$, so by the Cauchy--Schwarz inequality
$|u|^2\le d\sum_{\rm discarded}|a(y)|^2$. For the retained part,
$\binom wj\le d$ gives $|r|^2\le d\,|r|^2/\binom wj$, and the selected
rows are distinct rows of \eqref{eq:sgenergy}, so
$\sum|r|^2\le d\mathcal E$. For the discarded part fix $y$. It enters only
rows whose window contains a bounding down of one of its long gaps, at
most $2w$ windows for each long gap, and the exterior $E=y\setminus W$ is
determined by $y$ and $W$. So $y$ enters at most $2wD(y)$ selected rows
as a discarded term, and by \eqref{eq:sgD} the total discarded weight is
at most $2w\mathcal E$. Altogether $2d\mathcal E+2d\cdot2w\mathcal E=K\mathcal E$.
The restriction to a long gap next to the window is what keeps the ring
length out of the constant. A long gap far from the window is allowed in
a retained term.

\subsection{Motifs and the weighted cascade}\label{sec:sgcascade}
A motif of a configuration $x$ is an occurrence of the segment $(p{+}1,p^m,p{+}1)$, $m\ge0$, of Proposition \ref{prop:characterization} in the cyclic gap word of $x$, with the two end gaps at distinct positions of the word. Let $M_m(x)$ be the number of motifs of $x$ with parameter $m$, $M(x)=\sum_mM_m(x)$, and
$B_m=\sum_xM_m(x)|a(x)|^2$. The aim of this subsection is
\begin{equation}\label{eq:sgcascade}
\sum_xM(x)|a(x)|^2=\sum_mB_m\le187K\mathcal E .
\end{equation}

\paragraph{The rows of a motif.} Unwrap the arc of a motif as
$u\to a_1\to\dots\to a_{m+1}\to v$ with the gaps $p{+}1,p,\dots,p,p{+}1$,
so that the open arc $(u,v)$ contains exactly the $m+1$ interior downs.
For $p\ge3$ the arc length $(m+2)p+2$ is not a multiple of $p$, so the
arc is a proper part of the ring. For $p=2$ it may be the whole ring with
$v=u+L$ in the unwrapped coordinate, and nothing below changes, since the
windows used lie strictly inside the arc. Every window below changes only
the two gaps adjacent to the moved down, so a placement that creates a
long gap creates it next to a down inside $W$, and its discard is
admissible.

For $m=0$ take $W=[a_1-1,a_1+p-1]$, which contains the single down $a_1$.
A placement $q\in W$ keeps both gaps $q-u$ and $v-q$ at most $p+1$ only
for $q=a_1$. After the admissible discards $R=a(x)$.

For $m=1$ take $W=[a_1,a_2]$, which contains exactly the two downs $a_1$
and $a_2=a_1+p$, with $u$ and $v$ outside. A placement pair $q<q'$ in $W$
keeps $q-u\le p+1$ only for $q=a_1$ and $v-q'\le p+1$ only for $q'=a_2$.
After the admissible discards $R=a(x)$.

For $m\ge2$ and each interior index $i\in\{2,\dots,m\}$ take
$W=[a_i-1,a_i+p-1]$, which contains the single down $a_i$, whose two
neighbors lie at distance exactly $p$. The placements that create no
long gap are $a_i-1$, $a_i$ and $a_i+1$, all inside $W$, so after the
admissible discards
\begin{equation}\label{eq:sgrowint}
R=a(x_-)+a(x)+a(x_+),
\end{equation}
with $x_\pm$ the configuration in which $a_i$ is moved to $a_i\pm1$. In
$x_+$ the gaps $(p,p)$ around $a_i$ become $(p{+}1,p{-}1)$, and the
segment from the first end gap of the motif through the new $p{+}1$ gap is a motif of parameter $i-2$. In $x_-$ they become $(p{-}1,p{+}1)$, and the
segment from the new $p{+}1$ gap through the last end gap of the motif is a motif of parameter $m-i$. Both parameters are at most $m-2$. Both
$x_\pm$ have $n$ downs, since the moved down stays at distance $p-1\ge1$
from its neighbor.

\paragraph{Distinct rows.} A row with $j=1$ determines its configuration
as $E$ together with the second site of $W$, and a row with $j=2$ as $E$
together with the two end sites of $W$. Within one configuration, the
gaps adjacent to the moved down are $(p{+}1,p{+}1)$ for an $m=0$ row and
$(p,p)$ for an interior row, and in the interior case scanning from the
mover in both directions to the first gaps different from $p$ recovers
the two end gaps of the motif. For $m=1$ the window $[a_1,a_1+p]$ determines the motif. So the map from a configuration, a motif of it and
an interior index to rows is injective, and the family of all rows of all motifs of all configurations is a family of distinct rows with admissible
discards. By \eqref{eq:sgbudget}, if $S_m$ denotes the sum of $|R|^2$
over the rows of the motifs of parameter $m$, then $\sum_mS_m\le K\mathcal E$.

\paragraph{Parents of a created motif.} Fix a configuration $y$ and a motif of $y$ of parameter $\ell$. If this motif was created by a right move from some $x$, the moved down created the last $p{+}1$ gap of the motif
and left a $p{-}1$ gap after it, and the reverse move is determined: move
the down at the right end of that $p{+}1$ gap one site to the left. If it
was created by a left move, the moved down created the first $p{+}1$ gap
and left a $p{-}1$ gap before it, and the reverse move acts at the left
end of that gap. Each reverse move produces one candidate parent $x$,
and the mover and the scan above determine the parent's motif. So every motif of $y$ has at most two parents in total, across all parameters,
each of parameter at least $\ell+2$.

\paragraph{Weights.} For a motif with $m\ge2$ there are $s_m=m-1$
interior rows, each giving by \eqref{eq:sgrowint}
\[
|a(x)|^2\le3|R|^2+3|a(x_-)|^2+3|a(x_+)|^2 .
\]
For $m\in\{0,1\}$ there is one row with $|a(x)|^2=|R|^2$, so $B_m=S_m$,
and we put $s_m=1$. Choose the nonincreasing weights
$\omega_0=\omega_1=187$, $\omega_2=\omega_3=31$, $\omega_4=\omega_5=5$,
$\omega_6=\omega_7=2$ and $\omega_m=1$ for $m\ge8$. Multiply the
inequality of every interior row by the weight $\omega_m$ of its motif and sum over all rows of all motifs of all configurations. On the left the motif of parameter $m$ in configuration $x$ is counted $s_m$ times, giving
$\sum_ms_m\omega_mB_m$. On the right the terms $3|R|^2$ give at most
$187(S_0+S_1)+3\sum_{m\ge2}\omega_mS_m$. Each child term
$3|a(x_\pm)|^2$ belongs to a created motif of parameter $\ell\le m-2$ in
the configuration $x_\pm$, which has at most two parents of weight at
most $\omega_{\ell+2}$, since the weights are nonincreasing, so the child
terms sum to at most $6\sum_\ell\omega_{\ell+2}B_\ell$. Hence
\[
\sum_m\bigl(s_m\omega_m-6\omega_{m+2}\bigr)B_m\le187(S_0+S_1)
+3\sum_{m\ge2}\omega_mS_m\le187\sum_mS_m\le187K\mathcal E ,
\]
using $3\omega_m\le93\le187$ for $m\ge2$. The coefficients
$s_m\omega_m-6\omega_{m+2}$ are $1,1,1,32,3,8,4,6$ for $m=0,\dots,7$ and
$m-7\ge1$ for $m\ge8$, all at least $1$. All sums are finite because
$m<n$. This proves \eqref{eq:sgcascade}.

\subsection{The deficit inequality and the proof of (ii)}\label{sec:sgdeficit}
Write $e_i=g_i-p$ for the deviations, so $\sum_ie_i=L-pn$. Delete the
zeros to form the reduced cyclic word, with $r$ positive and $s$ negative
letters. The positive deviations sum to $r+D(x)$, since a positive gap
contributes $1+(g_i-p-1)_+$, and the negative deviations sum to at most
$-s$. In a cyclic word with $r$ positive and $s\ge1$ negative letters the
positive letters form at most $s$ maximal runs, so at least $r-s$ of the
cyclic adjacencies are positive-positive, and for $s=0$ and $r\ge2$ all
$r$ adjacencies are. A long gap touches at most two adjacencies, and
every positive-positive adjacency that touches no long gap is a pair of
$p{+}1$ gaps separated by $p$ gaps only, a motif. Hence
\begin{equation}\label{eq:sgdeficit}
L-pn\le r-s+D(x)\le M(x)+3D(x).
\end{equation}
If the reduced word is empty then $L=pn$. If it has one letter, the
letter equals $L-pn$, a positive multiple of $p$, so the gap is long and
$3D(x)\ge3(L-pn-1)\ge L-pn$.

Now let $n=\Nc-k$ with $1\le k\le\Nc-1$, so $L-pn=pk$. Multiplying
\eqref{eq:sgdeficit} by $|a(x)|^2$ and summing with \eqref{eq:sgcascade}
and \eqref{eq:sgD},
\[
pk\,\|\psi\|^2\le(187K+3)\,\mathcal E ,
\]
which is (ii) with $b_p=p/(187K+3)$. For $k=\Nc$ the sector is the single
all-up configuration with energy $L=p\Nc\ge b_p\Nc$.

\subsection{The union and the rows on the cubes}\label{sec:sgunion}
From here to Section \ref{sec:sgassembly}, $p\ge3$, $n=\Nc$ and
$\Nc\ge3$. The two-cell case is Section \ref{sec:sgtwocells}. Write
$x_t(\chi)$, $\chi\in\{0,1\}^{\Nc}$, for the vertices of the cubes, Lemma \ref{lem:expansion}, $\lambda_t=x_t(0\cdots0)$
for the lattices and $\mathcal U$ for the union. In
$\lambda_t=x_{t-1}(1\cdots1)$ the index $t-1$ is read modulo $p$ with a
shift of the cell index at the seam,
$x_{p-1}(1\cdots1)=\{pj+p\}=\{p(j+1)\}=\lambda_0$, cell $j$ of cube
$p-1$ being cell $j+1$ of cube $0$. A word $\chi$ is mixed when it is neither $0\cdots0$ nor $1\cdots1$, as in Lemma \ref{lem:expansion}, and a mixed configuration lies in exactly one cube. By Proposition \ref{prop:characterization} together
with the long-gap rule, a configuration lies in $\mathcal U$ exactly when
$D(x)=M(x)=0$. Hence by \eqref{eq:sgcascade} and \eqref{eq:sgD}
\begin{equation}\label{eq:sgoutside}
O:=\sum_{x\notin\mathcal U}|a(x)|^2\le\sum_x\bigl(M(x)+D(x)\bigr)|a(x)|^2
\le(187K+1)\mathcal E\le A\mathcal E .
\end{equation}

\paragraph{Edge rows.} For a cube edge between two mixed words $\chi$ and
$\chi+e_c$ with $\chi_c=0$, put $s=pc+t$. The two configurations differ
only in the down of cell $c$, at $s$ or $s+1$. Take $W=[s,s+p]$ if
$\chi_{c+1}=1$ and $W=[s-1,s+p-1]$ otherwise. In both cases $W$ contains
the down of cell $c$ and no other, because the down of cell $c+1$ sits at
$s+p+\chi_{c+1}$ and the down of cell $c-1$ at $s-p+\chi_{c-1}\le s-2$
for $p\ge3$. The exterior $E$ contains downs at both residues $t$ and
$t+1$ modulo $p$, since both words are mixed, so a placement $q\in W$
with $E\cup\{q\}\in\mathcal U$ must lie in cube $t$, which the ordered
residue pair fixes for $p\ge3$, and must fill cell $c$ at residue $t$ or
$t+1$. The retained sum is
\begin{equation}\label{eq:sgedge}
R=a(x_t(\chi))+a(x_t(\chi+e_c)),
\end{equation}
and every discarded placement lies outside $\mathcal U$.

\paragraph{Lattice rows.} At the lattice $\lambda_t$ take the single
site $h=t$, the down of cell $0$, and $W=[h-1,h+p-1]$. The exterior
consists of the other $\Nc-1$ downs of $\lambda_t$, all at residue $t$.
A placement $q\in W$ with $E\cup\{q\}\in\mathcal U$ lies in cube $t-1$ or
in cube $t$ and fills the missing cell, so $q\in\{h-1,h,h+1\}$. The
remaining sites of $W$ are excluded as follows. The sites $h+2,\dots,
h+p-2$ carry residues $t+2,\dots,t+p-2$, which make two non-adjacent
residues with the exterior, outside the union. The far site $h+p-1$ carries the
residue $t-1$ again, and a down there sits at distance $1$ from the down
at $h+p$, a gap outside the union alphabet $\{p-1,p,p+1\}$ because
$p\ge3$. Write $z_t^+=x_t(e_0)$ for the placement at $h+1$ and $z_t^-$
for the placement at $h-1$, the configuration of cube $t-1$ in which
every cell sits at residue $t$ except the cell holding $h$. The retained
sum is
\begin{equation}\label{eq:sglattice}
R=a(z_t^-)+a(\lambda_t)+a(z_t^+).
\end{equation}

\paragraph{Distinctness.} For an edge row the exterior occupies
$\Nc-1$ of the disjoint pairs $\{pj+t,pj+t+1\}$ with both residues
present, which determines the cube $t$, the missing cell $c$ and the bits
of all other cells, and $W$ is then fixed by $\chi_{c+1}$. For a lattice
row the exterior has a single residue and a single missing cell, which
determine $t$ and $h$. An edge exterior has two residues and a lattice
exterior one. So the rows of this subsection are distinct. Write $T_e$
for the sum of $|R|^2$ over all edge rows of all cubes and $T_f$ for the
sum over the $p$ lattice rows.

\subsection{The repair count}\label{sec:sgrepair}
A configuration $y\notin\mathcal U$ enters the rows of the previous
subsection only as a discarded placement, and we bound the number of
such rows. Suppose $y$ is a discarded term of a row with window $W$,
exterior $E=y\setminus W$ and $y\cap W=\{q\}$, and let $q'\in W$ be a
retained placement, so that $y'=E\cup\{q'\}\in\mathcal U$. The move
$q\to q'$ crosses no other down of $y$, since $W$ contains none.

If $y$ has a long gap, fix one. If $q$ is not one of its two bounding
downs, the gap survives the move unless $q'$ lands inside it, and then
$W$, which contains $q$ and $q'$ and consists of consecutive sites,
contains a bounding down of that gap, against $y\cap W=\{q\}$. So $q$
bounds the fixed long gap, which leaves at most $2w$ windows.

If $y$ has no long gap it has a motif, by the characterization above. Fix
one, with downs $u,a_1,\dots,a_{m+1},v$. If $q$ is none of these downs
and the move stays outside the arc, the motif survives in $y'$. If $q$ is
none of them and the move enters the arc, $W$ contains $u$ or $v$,
against $y\cap W=\{q\}$. If $q=a_i$ with $2\le i\le m$, the move changes
the two gaps $(p,p)$ at $q$ into $(p+\delta,p-\delta)$ with $\delta\ne0$,
which produces a long gap for $|\delta|\ge2$ and a shorter motif for $|\delta|=1$ as in Section \ref{sec:sgcascade}, so $y'\notin\mathcal U$.
Hence $q\in\{u,a_1,a_{m+1},v\}$, which leaves at most $4w$ windows.

Each row of Section \ref{sec:sgunion} has $j=1$ and at most $w$ terms,
so the argument of \eqref{eq:sgbudget}, with $w$ in place of $d$ and with
\eqref{eq:sgoutside} and the count $4w$ in place of \eqref{eq:sgD} and
the count $2wD(y)$, gives
\begin{equation}\label{eq:sgrowsbound}
T_e+T_f\le2w\mathcal E+2w\cdot4w\,O=2w\mathcal E+8w^2O .
\end{equation}

\subsection{The variance bound on the cubes}\label{sec:sgvariance}
Fix a cube $t$ and put $f(\chi)=(-1)^{|\chi|}a(x_t(\chi))$ on the mixed
words. For a mixed edge,
$|f(\chi)-f(\chi+e_c)|=|a(x_t(\chi))+a(x_t(\chi+e_c))|$, the modulus of
the retained sum \eqref{eq:sgedge}, so the sum of the squared differences
of $f$ over the mixed edges of cube $t$ is its contribution $T_e^{(t)}$ to
$T_e$. Extend $f$ to the two corners by the mean of $f$ over the $\Nc$
neighbors of each. At the corner $0\cdots0$ the added squared
differences are
$\sum_i|f(e_i)-\bar f|^2=\Nc^{-1}\sum_{i<j}|f(e_i)-f(e_j)|^2$, and
$|f(e_i)-f(e_j)|^2\le2|f(e_i)-f(e_i+e_j)|^2+2|f(e_i+e_j)-f(e_j)|^2$,
where every edge between the first and the second layer of the cube
appears for exactly one pair $i<j$. So the corner adds at most
$2\Nc^{-1}T_e^{(t)}$, and the corner $1\cdots1$ likewise, also when
$\Nc=3$ and the two layers used coincide. The extended $f$ has squared
edge energy at most $(1+4/\Nc)T_e^{(t)}$ over all edges of the cube. The
characters $\chi\mapsto(-1)^{\sum_{i\in J}\chi_i}$ form an orthogonal
eigenbasis of the cube Laplacian with eigenvalues $2|J|$, and only
$J=\emptyset$ gives $0$, so the sum of the squared deviations of $f$ from
its mean $\epsilon_t$ over the whole cube is at most one half of the edge
energy. Restricting to the mixed words and summing over $t$,
\begin{equation}\label{eq:sgvariance}
V:=\sum_t\sum_{\chi\ \rm mixed}\bigl|a(x_t(\chi))-(-1)^{|\chi|}\epsilon_t\bigr|^2
\le\tfrac12\Bigl(1+\frac4{\Nc}\Bigr)T_e\le\tfrac76T_e .
\end{equation}

\subsection{Assembly for three or more cells}\label{sec:sgassembly}
Put $\phi=2^{\Nc/2}\sum_t\epsilon_tc_t\in\mathcal C$. By the expansion of
Lemma \ref{lem:expansion}, $\phi$ has amplitude $(-1)^{|\chi|}\epsilon_t$
at the mixed word $\chi$ of cube $t$ and $\epsilon_t+(-1)^{\Nc}\epsilon_{t-1}$ at
$\lambda_t$, and since $\phi$ is a kernel state its lattice row
\eqref{eq:sglattice} vanishes, $\phi(z_t^-)+\phi(\lambda_t)+\phi(z_t^+)=0$.
Subtracting it from the lattice row of $\psi$,
\[
|a(\lambda_t)-\phi(\lambda_t)|^2\le3|R_t|^2+3|a(z_t^-)-\phi(z_t^-)|^2
+3|a(z_t^+)-\phi(z_t^+)|^2 .
\]
The word of $z_t^+$ has weight $1$ in cube $t$ and the word of $z_t^-$
has weight $\Nc-1$ in cube $t-1$, distinct for $\Nc\ge3$, so over the $p$
lattice rows each mixed configuration appears at most once, and the
mixed errors summed over the lattice rows are at most $V$. Collecting
the weight outside the union, the mixed errors and the lattice errors,
\begin{align*}
\dist(\psi,\mathcal C)^2&\le\|\psi-\phi\|^2\le O+V+3V+3T_f
\le O+8(T_e+T_f)\\
&\le(1+64w^2)\,O+16w\,\mathcal E\le \Gamma_p\,\mathcal E
\end{align*}
by \eqref{eq:sgvariance}, \eqref{eq:sgrowsbound} and \eqref{eq:sgoutside}.
This is (i) for $p\ge3$ and $\Nc\ge3$.

\subsection{Two cells}\label{sec:sgtwocells}
Let $p\ge3$ and $\Nc=2$, $L=2p$. By \eqref{eq:sgD} the weight on
configurations with a long gap is at most $\mathcal E$, and the remaining
configurations are the $p$ lattice pairs $\{b,b+p\}$ and the $2p$ near
pairs $\{b,b+p-1\}$, $b\in\mathbb Z_{2p}$, which form the union (Remark
\ref{rem:nc2}). Write $\Lambda_b=a(\{b,b+p\})$, so
$\Lambda_{b+p}=\Lambda_b$, and $\mu_b=a(\{b,b+p-1\})$. Select for each
$b\in\mathbb Z_{2p}$ the window $[b+1,b+p+1]$ with exterior $\{b\}$ and
the window $[b,b+p]$ containing both downs. Retaining the placements
with both cyclic distances in $\{p-1,p,p+1\}$, the retained sums are
\[
u_b=\mu_b+\Lambda_b+\mu_{b+p+1},\qquad v_b=\mu_b+\Lambda_b+\mu_{b+1},
\]
every discarded placement having a long gap bounded by a down inside the
window, so the discards are admissible, and the $4p$ rows are distinct.
By \eqref{eq:sgbudget}, $\sum_b(|u_b|^2+|v_b|^2)\le K\mathcal E$. Put
$m_b=\tfrac12(\mu_b+\mu_{b+p})$, which is $p$-periodic. The crystal $c_t$
has amplitude $\tfrac12$ at the lattice pairs $\{t,t+p\}$ and
$\{t+1,t+p+1\}$ and $-\tfrac12$ at the near pairs $\{t+1,t+p\}$ and
$\{t+p+1,t\}$, so the vector $\phi=-2\sum_{t=0}^{p-1}m_{t+1}c_t$ has
amplitude $m_b$ at the near pair $\{b,b+p-1\}$ and $-m_b-m_{b+1}$ at the
lattice pair $\{b,b+p\}$. The error at the near pairs is
$\sum_b|\mu_b-m_b|^2=\tfrac14\sum_b|\mu_b-\mu_{b+p}|^2
=\tfrac14\sum_b|u_b-v_b|^2$, the error at the lattice pairs is
$\sum_{b=0}^{p-1}|\Lambda_b+m_b+m_{b+1}|^2
=\sum_{b=0}^{p-1}\bigl|\tfrac12(v_b+v_{b+p})\bigr|^2$, and together they
are at most $\sum_b(|u_b|^2+|v_b|^2)\le K\mathcal E$. Hence
$\dist(\psi,\mathcal C)^2\le(K+1)\mathcal E\le \Gamma_p\mathcal E$,
which is (i) at two cells.

\subsection{The field}\label{sec:sgfield}
In $\mathcal H_n$ the operator $H_p-hS^z_{\rm tot}$ equals
$H_p-h(\tfrac L2-n)$, and relative to the crystal energy
$-h(\tfrac L2-\Nc)$ it is $H_p+h(n-\Nc)$. For $n>\Nc$ positivity of $H_p$
gives at least $h$ above the crystal energy. For $n=\Nc-k$, (ii) gives at
least $(b_p-h)k\ge b_p-h$. In $\mathcal H_{\Nc}$ the field is a constant
and (i) gives $\Delta_p$ above the crystals. So for $0<h<b_p$ the ground space on the full Hilbert space is the crystal span and the gap is at least $\min(\Delta_p,h,b_p-h)$, which is (iii). This completes the
proof of Theorem \ref{thm:sectorgap}.

\section{The zero-field gap on the full space, at every rank}\label{sec:fullgap}
Let $\gamma(H_p)$ denote the smallest positive eigenvalue of $H_p$ on
the full Hilbert space of the ring, the gap above the entire kernel, with
no field and no restriction on the magnetization. At $p=2$ that kernel is the two-dimensional crystal span. From rank three on it is macroscopic. Besides the $p$ crystals it contains every state obtained
by flipping free spins of a crystal, $p\,2^{(p-2)\Nc}$ product states,
not all linearly independent, spread over the sectors between the designated one and its spin-reversed
image, and more (Section \ref{sec:sectors}). A gap above all of it is a
statement in every one of these sectors at once, and the cascade of
Section \ref{sec:sectorgap} does not reach it, because the dictionary
rows of a sector with free spins have many retained terms that carry no
motif.

\begin{theorem}[Zero-field gap above the entire kernel at every rank]
\label{thm:fullgap}
For every $p\ge2$ there is $\gamma_p>0$ such that for every $\Nc\ge2$,
on the full Hilbert space of the ring of $p\Nc$ sites,
\[
H_p\;\ge\;\gamma_p\bigl(\Id-\Pi_{\ker H_p}\bigr).
\]
\end{theorem}
\noindent The constant $\gamma_p$ depends on the rank only, and the
proof gives no useful value for it. Theorem \ref{thm:gap34} below gives
explicit values at ranks $3$ and $4$. The proof is the block method of
Fannes, Nachtergaele and Werner \cite{fnw1992}, with the angle between
the kernels of overlapping block pairs bounded by the construction of
Sections \ref{sec:basis} to \ref{sec:angle}.

\subsection{Reduction to overlap constants}\label{sec:blocks}
Let $B_0,\dots,B_{m-1}$, $m\ge4$, be a cyclic partition of the ring into
consecutive blocks of at least $p$ sites each. For an interval $D$ of
the ring let $H_D$ be the sum of the window projectors $P_W$ over the
windows $W\subseteq D$, let $K_D=\ker H_D$, and let $G_D$ be the
orthogonal projector onto $K_D$, acting as the identity outside $D$.
Write $I_i=B_i\cup B_{i+1}$ and $Q_i=\Id-G_{I_i}$.

\begin{lemma}[Two-cover bound]\label{lem:twocover}
$2H_p\ge\sum_iH_{I_i}$ and $\ker H_p=\bigcap_iK_{I_i}=\ker\sum_iQ_i$.
\end{lemma}
\begin{proof}
A window of $p+1$ sites that starts in $B_i$ ends in $B_i\cup B_{i+1}$,
since $|B_{i+1}|\ge p$, so it lies in at least one union $I_i$. It lies
in two unions exactly when it is contained in a single block, and never
in three, because three consecutive unions share no block pair. So every
$P_W$ appears once or twice on the right. Every $P_W$ is positive
semidefinite, so $\ker H_p=\bigcap_W\ker P_W=\bigcap_iK_{I_i}$, and
$\ker Q_i=K_{I_i}$.
\end{proof}

Let $g_i>0$ be the smallest positive eigenvalue of $H_{I_i}$, so that
$H_{I_i}\ge g_iQ_i$, and $g=\min_ig_i$. Then
\begin{equation}\label{eq:HF}
H_p\ge\tfrac g2F,\qquad F=\sum_iQ_i,\qquad \ker H_p=\ker F .
\end{equation}

\begin{lemma}[Two projections, \cite{fnw1992}, Lemma 6.3]\label{lem:anticomm}
Let $G$ and $G'$ be orthogonal projectors with ranges $X$ and $Y$, let
$\Pi_Z$ be the projector onto $Z=X\cap Y$, let
$c=\|GG'-\Pi_Z\|$, and $Q=\Id-G$, $Q'=\Id-G'$. Then
\[
QQ'+Q'Q\;\ge\;-c\,(Q+Q').
\]
\end{lemma}
\begin{proof}
By the two-subspace theorem of Halmos \cite{halmos1969} the space is the
orthogonal sum of the four subspaces $X\cap Y$, $X\cap Y^\perp$,
$X^\perp\cap Y$, $X^\perp\cap Y^\perp$, on each of which $G$ and $G'$
act as $0$ or $\Id$, and of two-dimensional subspaces reducing both
projectors, on each of which $G$ and $G'$ project onto two lines at an
angle $\vartheta\in(0,\pi/2)$. On the four subspaces $G$ and $G'$
commute, $QQ'=Q'Q$ is a projector and the left side is $2QQ'\ge0$. On a
plane, $Q$ and $Q'$ project onto the lines orthogonal to the two given
ones, which meet at the same angle $\vartheta$, so $Q+Q'$ has the
eigenvalues $1\pm\cos\vartheta$, and from $(Q+Q')^2=Q+Q'+QQ'+Q'Q$ the
anticommutator has the eigenvalues $\mu(\mu-1)$ for $\mu=1\pm\cos\vartheta$,
that is $\pm\cos\vartheta\,\mu$. Hence
$QQ'+Q'Q\ge-\cos\vartheta\,(Q+Q')$ on the plane. The number
$\cos\vartheta$ is a principal cosine between $X$ and $Y$ off $Z$, and
the largest such cosine is $\|GG'-\Pi_Z\|=c$, because $GG'-\Pi_Z$
vanishes on the four subspaces and equals $GG'$ on the planes, where its
norm is $\cos\vartheta$.
\end{proof}

\begin{lemma}[Weighted cycle]\label{lem:cycle}
Let $c_i=\|G_{I_i}G_{I_{i+1}}-\Pi_{K_{I_i}\cap K_{I_{i+1}}}\|$, let $C$
be the symmetric $m\times m$ matrix with $C_{i,i+1}=C_{i+1,i}=c_i$ and
zero elsewhere, indices modulo $m$, and let $\rho(C)$ be its spectral
radius. Then $F^2\ge(1-\rho(C))F$ and
\[
\gamma(H_p)\;\ge\;\tfrac g2\bigl(1-\rho(C)\bigr).
\]
If every $c_i\le c$ then $\rho(C)\le2c$.
\end{lemma}
\begin{proof}
For a vector $v$ put $u_i=\|Q_iv\|$. Then
$\langle v,F^2v\rangle=\sum_iu_i^2+\sum_{i\ne j}\operatorname{Re}\langle Q_iv,Q_jv\rangle$, the left side being real.
If $i$ and $j$ are not adjacent the unions $I_i$ and $I_j$ are disjoint,
which uses $m\ge4$, so $Q_i$ and $Q_j$ act on different tensor factors,
commute, and their product is a projector, whence
$\langle Q_iv,Q_jv\rangle=\langle v,Q_iQ_jv\rangle\ge0$. For adjacent
indices decompose the space as in the proof of Lemma
\ref{lem:anticomm}. On the four commuting parts
$\langle Q_iv_b,Q_{i+1}v_b\rangle=\langle v_b,Q_iQ_{i+1}v_b\rangle\ge0$.
On a plane $b$ the vectors $Q_iv_b$ and $Q_{i+1}v_b$ lie on two lines at
an angle whose cosine is at most $c_i$, so $\operatorname{Re}\langle Q_iv_b,Q_{i+1}v_b\rangle\ge-c_i\|Q_iv_b\|\,\|Q_{i+1}v_b\|$, and
summing over the planes with the Cauchy--Schwarz inequality gives $\operatorname{Re}\langle Q_iv,Q_{i+1}v\rangle\ge-c_iu_iu_{i+1}$. Therefore
$\langle v,F^2v\rangle\ge\sum_iu_i^2-2\sum_ic_iu_iu_{i+1}
=u^{\mathsf T}(\Id-C)u\ge(1-\rho(C))|u|^2=(1-\rho(C))\langle v,Fv\rangle$.
On an eigenvector of $F$ with eigenvalue $\lambda>0$ this reads
$\lambda\ge1-\rho(C)$, so $F\ge(1-\rho(C))(\Id-\Pi_{\ker F})$, and
\eqref{eq:HF} gives the bound on $\gamma(H_p)$. If every $c_i\le c$, the
row sums of the nonnegative matrix $C$ are at most $2c$, which bounds
$\rho(C)$.
\end{proof}

The cosine $c_i$ is a property of the three blocks $B_i,B_{i+1},B_{i+2}$
alone. For three consecutive intervals $A,B,C$ of the ring whose union
is a proper interval, which holds for three consecutive blocks when
$m\ge4$, the kernels $K_{AB}$ and $K_{BC}$ are subspaces of
$\mathcal H_{A\cup B\cup C}$ tensored with the full space of the rest of
the ring, a tensor factor that leaves principal angles unchanged, and
$K_{AB}\cap K_{BC}=K_{ABC}$ whenever $|B|\ge p$, since a window of $p+1$
sites that meets both $A$ and $C$ would have to contain all of $B$.
Write
\begin{equation}\label{eq:cabc}
c(A,B,C)=\|G_{AB}G_{BC}-G_{ABC}\|
\end{equation}
for the largest principal cosine between $K_{AB}$ and $K_{BC}$ off their
intersection, computed on the open chain $A\cup B\cup C$. Then
$c_i=c(B_i,B_{i+1},B_{i+2})$. The rest of this section bounds
\eqref{eq:cabc}.

\subsection{A triangular singlet basis on an open chain}\label{sec:basis}
Consider an open chain of $n$ sites, numbered $1$ to $n$, with bonds
$h=1,\dots,n-1$ joining the sites $h$ and $h+1$. Write the computational
basis as words $w\in\{0,1\}^n$, with $1$ for spin up and $0$ for spin
down. Call bond $h$ a peak of $w$ if $w_hw_{h+1}=10$. Two peaks of one
word are disjoint, since the second site of a peak carries $0$ and the
first site carries $1$. Let $s=|10\rangle-|01\rangle$, an unnormalized
singlet, and let $\psi_w$ be the vector obtained from $|w\rangle$ by
replacing every peak of $w$ by $s$.

\begin{lemma}[Coordinate kernels]\label{lem:coordinates}
\begin{itemize}
\item[(a)] The vectors $\psi_w$, $w\in\{0,1\}^n$, form a basis of the
chain's Hilbert space.
\item[(b)] For a fixed bond $h$, the $\psi_w$ with a peak at $h$ form a
basis of the singlet range at $h$, the range of the singlet projector of
the sites $h,h+1$ tensored with the full space of the other sites.
\item[(c)] For any list $\mathcal W$ of windows of the chain,
\begin{equation}\label{eq:coordker}
\bigcap_{W\in\mathcal W}\ker P_W=\operatorname{span}\{\psi_w:\ \text{every }
W\in\mathcal W\text{ contains a peak of }w\},
\end{equation}
where a window contains a peak if it contains both of its sites.
\end{itemize}
\end{lemma}
\begin{proof}
(a) Expanding the singlets, $\psi_w=|w\rangle+\sum\pm|w'\rangle$ over the
words $w'$ obtained from $w$ by changing some of its peaks from $10$ to
$01$. Each such $w'$ is smaller than $w$ in the lexicographic order with
$1>0$, since the first position where they differ carries $1$ in $w$ and
$0$ in $w'$. The matrix of the $\psi_w$ in the computational basis is
therefore triangular with unit diagonal, and the $\psi_w$ are a basis.

(b) A $\psi_w$ with a peak at $h$ carries $s$ on the sites $h,h+1$ and
lies in the singlet range at $h$. These vectors are independent by (a).
There are $2^{n-2}$ of them, one for each choice of the other $n-2$
letters, and the singlet range at $h$ has dimension $2^{n-2}$. So they
span it.

(c) The spins of a window $W$ are in the fully symmetric state exactly
when every adjacent transposition inside $W$ fixes them, since the
adjacent transpositions generate the symmetric group, and the singlet
projector of an adjacent pair is one half of the identity minus the
transposition. So $\ran P_W$ is the intersection over the bonds $h$ of
$W$ of the kernels of the singlet projectors at $h$, and its orthogonal
complement $\ker P_W$ is the sum over the bonds of $W$ of the singlet
ranges, each of which is spanned by a subset of the basis (a) by (b). A
sum of subspaces spanned by subsets of one basis is spanned by the union
of the subsets, and an intersection by the intersection of the subsets,
by the uniqueness of coordinates. Hence $\ker P_W$ is spanned by the
$\psi_w$ with a peak at some bond of $W$, and the intersection over
$\mathcal W$ is \eqref{eq:coordker}.
\end{proof}

The argument uses the full spin space and no symmetry. It needs an open
chain, because a ring carries no linear order of its words that is
compatible with every bond, and it is applied below only to intervals
cut out of the ring, for which the projectors $G_D$ are the orthogonal
projectors onto the coordinate subspaces \eqref{eq:coordker}. The basis
is not orthogonal, so $G_D$ is not diagonal in it. Only the ranges are
used.

\subsection{Enforcing the constraints across a cut}\label{sec:cut}
Let $A$, $B$, $C$ be consecutive intervals of an open chain, with
$a=|A|\ge p+1$, $b=|B|\ge p+1$ and $C$ of any length, including zero.
Number the chain $A\cup B\cup C$ from the left, so that the cut between
$A$ and $B$ lies between the sites $a$ and $a+1$. The windows that cross
the cut are $[u,u+p]$ with $a-p+1\le u\le a$, and their bonds all lie in
$[a-p+1,a+p-1]$. Set $t=p+1$ and
\[
J=[a-p,\,a+p+1],
\]
an interval of $2p+2$ sites containing both sites of every bond in
$[a-p,a+p]$.

For a word $w$ that contains a peak in the last window $[a-p,a]$ of $A$
and a peak in the first window $[a+1,a+p+1]$ of $B$, define the two
internal peaks nearest to the cut,
\begin{equation}\label{eq:ij}
\begin{gathered}
i(w)=\max\{h\in[a-p,a-1]:\ h\text{ is a peak of }w\},\\
j(w)=\min\{h\in[a+1,a+p]:\ h\text{ is a peak of }w\}.
\end{gathered}
\end{equation}
Let $\chi(w)\in\{0,1\}$ be $1$ exactly when every window crossing the
cut contains a peak of $w$.

\paragraph{The operator $R$.} On the computational words of $J$ define
the selection rule: select the peak $i$ of \eqref{eq:ij} if a peak exists
in $[a-p,a-1]$, the peak $j$ if one exists in $[a+1,a+p]$, and the bond
$a$ if it is a peak. Let $U$ replace the selected peaks, and only those,
by $s$, extended linearly, acting as the identity outside $J$. As in
Lemma \ref{lem:coordinates}(a), $U$ is triangular with unit diagonal in
the lexicographic order of the words of $J$, hence invertible, and the
rule depends on $p$ alone, so
\[
\kappa_p=\|U\|\,\|U^{-1}\|<\infty
\]
depends on $p$ alone. Let $D$ be the diagonal projector, in the
computational basis of $J$, onto the words of $J$ for which every window
crossing the cut contains a peak. Every such window lies inside $J$, so
$D$ is well defined. Put
\begin{equation}\label{eq:R}
R=UDU^{-1},\qquad\|R\|\le\kappa_p .
\end{equation}

\begin{lemma}[Key identity]\label{lem:key}
If $w$ has a peak in $[a-p,a-1]$ and a peak in $[a+1,a+p]$, then
\[
R\,\psi_w=\chi(w)\,\psi_w .
\]
\end{lemma}
\begin{proof}
Let $i=i(w)$ and $j=j(w)$. Form $\eta_w$ from $|w\rangle$ by replacing
every unselected peak of $w$ by $s$ and leaving the selected peaks, $i$,
$j$ and possibly $a$, in computational form. We show $U\eta_w=\psi_w$ and
$D\eta_w=\chi(w)\eta_w$, which together give
$R\psi_w=UDU^{-1}\psi_w=UD\eta_w=\chi(w)U\eta_w=\chi(w)\psi_w$.

Every peak of $w$ at a bond in $[i,j]$ is selected, since by the
maximality of $i$ and the minimality of $j$ only the bond $a$ can be a
peak strictly between them. Every other peak of $w$ lies at a bond
$h\le i-2$ or $h\ge j+2$, because peaks are disjoint, and occupies sites
outside the site interval $[i,j+1]$. The expansion of $\eta_w$ is a
signed sum of words $w'$ obtained from $w$ by changing some unselected
peaks from $10$ to $01$. Every $w'$ agrees with $w$ on the sites
$[i,j+1]$. Such a change can create new peaks, but only at the bonds
adjacent to the changed one, and a new peak at the bond $i-1$ would need
the letter $0$ at the site $i$, which carries $1$, so no new peak
appears at a bond in $[i-1,j+1]$. Hence for every $w'$ the maximal peak
in $[a-p,a-1]$ is $i$, the minimal peak in $[a+1,a+p]$ is $j$, and $a$
is a peak of $w'$ exactly when it is a peak of $w$. So $U$ selects the
same bonds $i$, $j$ and possibly $a$ in every word of $\eta_w$, each of
which carries $10$ there, and replacing them by $s$ in every term gives
$U\eta_w=\psi_w$, since the replacements act on disjoint sites.

For $D$, let $W=[u,u+p]$ be a window crossing the cut, so that its bonds
are $[u,u+p-1]$ with $u\le a\le u+p-1$. If $W$ contains a peak of $w'$ at
a bond $h<i$ then $u\le h<i\le a-1\le u+p-1$, so $W$ contains the bond
$i$. Likewise a peak at a bond $h>j$ forces $W$ to contain $j$. Since $i$
and $j$ are peaks of every $w'$, $a$ is a peak of $w'$ exactly when it is
one of $w$, and $w'$ has no other peak at a bond in $[i,j]$, the
indicator $\chi(w')$ depends only on $i$, $j$ and the status of $a$, and
equals $\chi(w)$. Hence $D\eta_w=\chi(w)\eta_w$.
\end{proof}

\subsection{A uniform angle and the decay of its cosine along the overlap}\label{sec:angle}
With $A,B,C$ as above let
\[
X=K_{AB},\qquad Y=K_{BC},\qquad Z=K_{ABC}=X\cap Y,
\]
the last equality because $b\ge p$, and set
\begin{equation}\label{eq:S}
S=R\,G_AG_B .
\end{equation}

\begin{lemma}[The oblique projection]\label{lem:S}
$\ran S\subseteq X$, $\ S|_X=\Id$, $\ SY\subseteq Z$, and
$\|\Id-S\|\le1+\kappa_p=:M_p$.
\end{lemma}
\begin{proof}
$G_A$ and $G_B$ commute and $G_AG_B$ is the projector onto
$K_A\cap K_B$, which by \eqref{eq:coordker} is the span of the $\psi_w$
whose words contain a peak in every window inside $A$ and in every
window inside $B$. Every such $w$ has a peak in the last window of $A$
and in the first window of $B$, so Lemma \ref{lem:key} applies and $R$
acts on this span as the coordinate projection onto the $\psi_w$ with
$\chi(w)=1$, that is onto the words that contain a peak in every window
inside $A$, inside $B$, or crossing the cut, which are all windows inside
$A\cup B$. So $R(K_A\cap K_B)=X$ and $\ran S=X$. A vector $x\in X$ lies
in $K_A\cap K_B$, since $H_{AB}\ge H_A+H_B$ term by term, and is a
combination of $\psi_w$ with $\chi(w)=1$, so $G_AG_Bx=x$ and $Rx=x$.
For $y\in Y$, $G_By=y$, and $G_A$ commutes with $G_{BC}$, so
$G_AG_By=G_Ay\in K_A\cap K_{BC}$, the span of the $\psi_w$ whose words
contain a peak in every window inside $A$ and inside $B\cup C$. These
words again have both internal peaks \eqref{eq:ij}, and $R$ keeps
exactly those with $\chi(w)=1$, whose words contain a peak in every
window inside $A$, inside $B\cup C$ or crossing the cut, which are all
windows of $A\cup B\cup C$. So $SY\subseteq Z$. Finally
$\|\Id-S\|\le1+\|R\|\,\|G_AG_B\|\le1+\kappa_p$.
\end{proof}

\begin{lemma}[Uniform angle]\label{lem:uniform}
Let $A$, $B$, $C$ be consecutive intervals with $|A|,|B|\ge p+1$ and
$|C|\ge1$, and $X$, $Y$, $Z$ as above. For every $y\in Y\ominus Z$,
\begin{equation}\label{eq:uniform}
\|G_{AB}\,y\|\le q_p\|y\|,\qquad q_p=\sqrt{1-M_p^{-2}}<1 .
\end{equation}
Consequently $c(A,B,C)\le q_p$ whenever $a,b\ge p+1$, for every length
of $C$.
\end{lemma}
\begin{proof}
$Sy\in Z$ by Lemma \ref{lem:S}, so $y\perp Sy$ and
$\|y\|^2\le\|y\|^2+\|Sy\|^2=\|y-Sy\|^2$. Since $S$ fixes $X$ pointwise,
$(\Id-S)G_{AB}=0$, and
\[
\|y\|\le\|y-Sy\|=\|(\Id-S)(y-G_{AB}y)\|\le M_p\|y-G_{AB}y\| .
\]
By orthogonality $\|y\|^2=\|G_{AB}y\|^2+\|y-G_{AB}y\|^2\ge\|G_{AB}y\|^2
+M_p^{-2}\|y\|^2$, which is \eqref{eq:uniform}. For $y\in Y\ominus Z$ one
has $G_{AB}y=(G_{AB}G_{BC}-G_{ABC})y$, and $G_{BC}-G_{ABC}$ is the
projector onto $Y\ominus Z$, so $\|G_{AB}G_{BC}-G_{ABC}\|\le q_p$.
\end{proof}

\begin{lemma}[Exponential decay]\label{lem:decay}
For $a,b\ge p+1$ and every length of $C$,
\begin{equation}\label{eq:decay}
c(A,B,C)=\|G_{AB}G_{BC}-G_{ABC}\|\le q_p^{\lfloor b/(p+1)\rfloor}.
\end{equation}
\end{lemma}
\begin{proof}
If $C$ is empty then $G_{AB}G_{B}=G_{AB}$, because $K_{AB}\subseteq K_B$, and the left side of \eqref{eq:decay} vanishes. Let $C$ be nonempty. For $0\le h\le b$ let $A_h$ be $A$ followed by the first $h$ sites of $B$, and $D_h$ the remaining sites of $B\cup C$, so that $A_0=A$,
$A_b=A\cup B$, $D_0=B\cup C$. Fix $y\in Y\ominus Z$ and put
$y_h=G_{A_h}y$. Then $y_h\in K_{D_h}$ and $y_h\perp Z$. Indeed the
windows inside $D_h$ are windows of $B\cup C$, so $G_{D_h}y=y$, and
$G_{D_h}$ commutes with $G_{A_h}$, so $G_{D_h}y_h=G_{A_h}G_{D_h}y=y_h$.
And $G_{A_h}$ fixes $Z$ pointwise and is self-adjoint, so
$\langle y_h,z\rangle=\langle y,G_{A_h}z\rangle=\langle y,z\rangle=0$
for $z\in Z$.

If $h+t\le b$, apply Lemma \ref{lem:uniform} to the three intervals
$A_h$, the next $t$ sites of $B$, and $D_{h+t}$, whose lengths are at
least $p+1$, exactly $p+1$, and arbitrary. The pair kernels are
$K_{A_{h+t}}$ and $K_{D_h}$ and the common kernel is again $Z$, so
$y_h\in K_{D_h}\ominus Z$ and
\[
\|y_{h+t}\|=\|G_{A_{h+t}}G_{A_h}y\|=\|G_{A_{h+t}}y_h\|\le q_p\|y_h\|,
\]
where $G_{A_{h+t}}G_{A_h}=G_{A_{h+t}}$ because $K_{A_{h+t}}\subseteq
K_{A_h}$. Starting from $\|y_0\|\le\|y\|$ and applying this
$k=\lfloor b/t\rfloor$ times gives $\|y_{kt}\|\le q_p^k\|y\|$, and
$G_{AB}y=G_{AB}y_{kt}$ has norm at most $\|y_{kt}\|$. Since
$G_{BC}-G_{ABC}$ projects onto $Y\ominus Z$ and
$G_{AB}G_{BC}-G_{ABC}=G_{AB}(G_{BC}-G_{ABC})$, the bound
\eqref{eq:decay} follows.
\end{proof}

\subsection{Proof of Theorem \ref{thm:fullgap}}\label{sec:fullgapproof}
Fix $p\ge2$, let $t=p+1$, choose an integer $k$ with
\[
c=q_p^{\,k}<\tfrac12,
\]
and put $\ell=kt$. Let $L=p\Nc\ge4\ell$ and write $L=m\ell+r$ with
$m\ge4$ and $0\le r<\ell$. Partition the ring into $m$ consecutive
blocks, $m-1$ of length $\ell$ and one of length $\ell+r$, so that every
block has a length in $[\ell,2\ell-1]$, at least $p+1$. Form the unions
$I_i$, the projectors $Q_i$ and $F=\sum_iQ_i$ of Section
\ref{sec:blocks}.

Each $H_{I_i}$ is the Hamiltonian of an open chain of $n\in[2\ell,3\ell-1]$
sites. It is a nonzero positive semidefinite operator on a
finite-dimensional space, nonzero because the all-up state has energy
$n-p>0$, so its smallest positive eigenvalue is positive, and
\[
g_p=\min_{2\ell\le n\le3\ell}\gamma\bigl(H_{[1,n]}\bigr)>0
\]
depends on $p$ alone. By Lemma \ref{lem:twocover} and \eqref{eq:HF},
$H_p\ge\frac{g_p}2F$ and $\ker H_p=\ker F$.

Three consecutive blocks have at most $3\ell+r\le L-\ell$ sites, since
only one block has length $\ell+r$ and $m\ge4$, so their union is a proper
interval of the ring and Lemma
\ref{lem:decay} applies to it with $a,b\ge\ell\ge p+1$, giving
$c_i\le q_p^{\lfloor b/t\rfloor}\le q_p^k=c$ for every $i$. Lemma
\ref{lem:cycle} with every $c_i\le c$ gives $F^2\ge(1-2c)F$, hence
$F\ge(1-2c)(\Id-\Pi_{\ker F})$ and
\[
H_p\;\ge\;\tfrac{g_p}2(1-2c)\bigl(\Id-\Pi_{\ker H_p}\bigr)
\qquad\text{for every }L\ge4\ell .
\]
For the finitely many rings with $2p\le L<4\ell$ the gap $\gamma(H_p)$
is positive by finite dimension, $H_p$ being nonzero. Let $\gamma_p$ be
the minimum of these finitely many gaps and of $\frac{g_p}2(1-2c)$. Then
$H_p\ge\gamma_p(\Id-\Pi_{\ker H_p})$ for every $\Nc\ge2$.
\qed

\paragraph{On the constants.} Every quantity in the proof is explicit
in principle. The norm $\kappa_p$ is the condition number of a fixed
triangular matrix of order $2^{2p+2}$, and its computed values are
$\kappa_2=50$, $\kappa_3=179$ and $\kappa_4=577$ to three digits, which
give $1-q_p$ of order $2\times10^{-4}$, $2\times10^{-5}$ and
$10^{-6}$. The number $k$ of nested steps needed for $q_p^k<\tfrac12$ is
then in the thousands at rank $2$, the blocks of the proof have
thousands of sites, and $g_p$ is the gap of open chains of that length,
for which the proof offers only the crude bound that a positive semidefinite matrix with integer entries, which $H_p$ becomes once its denominators are cleared, has smallest positive eigenvalue at least the reciprocal of a power of its norm, the product of its positive eigenvalues being a positive integer. The actual norm of
$\Id-S$ on the three-block chains of $3p+3$ sites is $2.1$, $6.1$ and
$14.4$ at ranks $2$, $3$ and $4$, far below $1+\kappa_p$, and the actual
cosines decay much faster than \eqref{eq:decay}.

\section{Quantitative bounds at ranks three and four}\label{sec:certificates}
\begin{theorem}[Explicit zero-field gaps at ranks $3$ and $4$]\label{thm:gap34}
$\gamma(H_3)\ge1/2400$ for every $\Nc\ge8$, and $\gamma(H_4)\ge1/32000$
for every $\Nc\ge68$.
\end{theorem}
The proof is the reduction of Section \ref{sec:blocks} with blocks of
two lengths, the overlap constants $c_i$ computed on open chains of $15$
and $20$ sites, and every inequality certified. It is computer assisted.
At rank $3$ every inequality is certified in exact integer arithmetic.
At rank $4$ every inequality is certified as well, in exact arithmetic
wherever the matrix width allows and in floating-point arithmetic with
an a priori rounding bound otherwise, and the three largest sectors of the
asymmetric triple $(4,8,8)$, matrices of order up to $31\,307$,
are certified exactly by a construction that uses the block structure of
the pencil and recovers an integer product from its residues modulo five
primes (Appendix \ref{app:certificates}). The constants are conservative
by three to five orders of magnitude against the finite-size gaps of
Table \ref{tab:small}, which is usual for the method, and they are not
claimed below the coverage thresholds, where finitely many sizes remain
and each has a positive gap by finite dimension.

\subsection{Highest-weight diagrams and the kernels of open chains}
\label{sec:diagrams}
All window projectors commute with the global $\mathrm{SU}(2)$, so every
kernel in sight is an invariant subspace. Inside the isotypic component
of total spin $s$, invariant subspaces correspond to subspaces of the
multiplicity space, which is isomorphic to the space of highest-weight
vectors of spin $s$, and this correspondence preserves sums,
intersections, orthogonality and angles. Principal angles between
invariant subspaces, and gaps of invariant operators, can therefore be
computed spin by spin on highest-weight vectors.

For $n$ spins one half and $s=n/2-k$, the highest-weight space of spin
$s$ has dimension $\binom nk-\binom n{k-1}$ and the basis of noncrossing
singlet diagrams, each diagram consisting of $k$ cups, pairs $(i,j)$ of
sites carrying the unnormalized singlet $|10\rangle-|01\rangle$, no two
cups crossing, and $n-2k$ through-lines carrying $|1\rangle$, with no
through-line inside a cup. The basis is linearly independent but not
orthogonal, and the Gram matrix of the diagrams has integer entries.

\begin{lemma}[Kernels in the diagram basis]\label{lem:kerdiag}
Let $W$ be a window of $p+1$ consecutive sites. The highest-weight
vectors of spin $s$ in $\ker P_W$ are spanned by the diagrams that have
a cup on an adjacent pair of sites inside $W$. Consequently, for a set
$\mathcal W$ of windows, the highest-weight vectors of spin $s$ in
$\ker\sum_{W\in\mathcal W}P_W$ are spanned by the diagrams that have an
adjacent cup inside every $W\in\mathcal W$, and the intersection of two
such kernels is spanned by the diagrams common to the two lists.
\end{lemma}
\begin{proof}
As in the proof of Lemma \ref{lem:coordinates}(c), $\ker P_W$ is the sum
over the adjacent pairs $(j,j+1)$ inside $W$ of the singlet ranges at
$(j,j+1)$. The highest-weight vectors of spin $s$ in the singlet range
at $(j,j+1)$ are the singlet on $(j,j+1)$ tensored with the
highest-weight vectors of spin $s$ on the remaining $n-2$ sites, and the
diagram basis of the latter, with the cup $(j,j+1)$ added, is exactly
the set of diagrams on $n$ sites with a cup at $(j,j+1)$, which remain
noncrossing. Sums and intersections of subspaces spanned by subsets of
one basis are spanned by the union and the intersection of the subsets.
\end{proof}

\subsection{Certified overlap constants and gaps}\label{sec:inertia}
Fix the chain $A\cup B\cup C$ and a spin $s$. Let $X$ be the list of
diagrams with an adjacent cup in every window of $A\cup B$ and in every
window of $C$, $Y$ the list for every window of $A$ and of $B\cup C$,
and $Z=X\cap Y$ the list for every window of the chain. These lists span
$K_{AB}\cap K_C$, $K_A\cap K_{BC}$ and $K_{ABC}$, and since
$G_{AB}G_{BC}=(G_{AB}G_C)(G_AG_{BC})$, the projectors of nested kernels
and of disjoint intervals commuting, the cosine between their spans off
$K_{ABC}$ is the constant $c(A,B,C)$ of \eqref{eq:cabc}. Let $G_{XX}$,
$G_{YY}$, $G_{XY}$ be the integer Gram matrices and $r=|Z|$.

\begin{lemma}[Inertia criterion]\label{lem:inertia}
For $0<\tau<1$, every principal cosine between $\operatorname{span}X$
and $\operatorname{span}Y$ off $\operatorname{span}Z$ is below $\tau$ if
and only if the symmetric matrix
\[
M(\tau)=\begin{pmatrix}\tau G_{XX}&G_{XY}\\G_{YX}&\tau G_{YY}\end{pmatrix}
\]
has exactly $r$ negative eigenvalues and no zero eigenvalue. The
coordinate vectors $(e_z,-e_z)$, $z\in Z$, span an $r$-dimensional
subspace on which $M(\tau)$ is negative definite.
\end{lemma}
\begin{proof}
For coefficient vectors $(\alpha,\beta)$ put $u=\sum_x\alpha_xx\in
\operatorname{span}X$ and $v=\sum_y\beta_yy\in\operatorname{span}Y$.
The map $(\alpha,\beta)\mapsto(u,v)$ is a linear isomorphism onto
$\operatorname{span}X\times\operatorname{span}Y$ because the diagrams
are independent, and $(\alpha,\beta)^{\mathsf T}M(\tau)(\alpha,\beta)
=\tau|u|^2+2\langle u,v\rangle+\tau|v|^2$. Write $u=z_1+u'$ and
$v=z_2+v'$ with $z_1,z_2\in\operatorname{span}Z$ and $u'$, $v'$ in the
orthogonal complements of $\operatorname{span}Z$ inside
$\operatorname{span}X$ and $\operatorname{span}Y$. The cross terms
$\langle z_1,v'\rangle$ and $\langle u',z_2\rangle$ vanish, so the form
splits into $\tau|z_1|^2+2\langle z_1,z_2\rangle+\tau|z_2|^2$, which has
exactly $r$ negative and $r$ positive directions, and
$\tau|u'|^2+2\langle u',v'\rangle+\tau|v'|^2$, which in the pair of
principal directions at angle $\vartheta$ is the form with matrix
$\bigl(\begin{smallmatrix}\tau&-\cos\vartheta\\-\cos\vartheta&\tau
\end{smallmatrix}\bigr)$, positive definite exactly when $c<\tau$ with
$c$ the largest cosine between the two complements, and with a
nonpositive direction otherwise. Sylvester's law of inertia transfers the signature to
$M(\tau)$. The vector $(e_z,-e_z)$ represents $u=z$, $v=-z$ and gives the
value $2(\tau-1)|z|^2<0$, and these $r$ vectors are independent.
\end{proof}

\begin{lemma}[Certificate]\label{lem:certificate}
Let $M$ be a symmetric matrix of order $n$ with an explicit
$r$-dimensional subspace on which it is negative definite. If there is a
matrix $\mathsf R$ with $n-r$ columns such that
$\mathsf R^{\mathsf T}M\mathsf R$ has positive diagonal and is strictly
diagonally dominant, then $M$ has exactly $r$ negative eigenvalues and
no zero eigenvalue.
\end{lemma}
\begin{proof}
A strictly diagonally dominant symmetric matrix with positive diagonal
is positive definite by Gershgorin's theorem, so $\mathsf R$ has full
column rank and $M$ is positive definite on the $(n-r)$-dimensional
range of $\mathsf R$. A symmetric matrix that is positive definite on a
subspace of dimension $n-r$ has at most $r$ eigenvalues that are not
positive, and one that is negative definite on a subspace of dimension
$r$ has at least $r$ negative eigenvalues.
\end{proof}

The trial matrix $\mathsf R$ of Lemma \ref{lem:certificate}, whose
inertia count rests on Lemma \ref{lem:inertia}, is built from the eigenvectors of $M(\tau)$
belonging to its $n-r$ largest eigenvalues, each divided by the square
root of its eigenvalue, multiplied by a power of two and rounded to integers, so that $\mathsf R^{\mathsf T}M(\tau)\mathsf R$ is close to the square of that power times the identity. The power is $2^{20}$ for the rank-three overlaps and the open chains, $2^{26}$ for the dense rank-four overlaps and $2^{30}$ for the structured construction of Appendix \ref{app:certificates}. The dominance of this product is established in one
of two ways. The exact certificate forms the product in integer
arithmetic, after scaling $M(\tau)$ by the denominator of $\tau$, with
the entries of $\mathsf R$ split into two-bit digits so that every
partial product is an exact double-precision number, and checks
dominance on the integers. The margin of a row is the diagonal entry
minus the sum of the moduli of its off-diagonal entries, divided by the
diagonal entry. The floating-point certificate forms
the product in double precision and bounds the rounding error entrywise
by the standard bound for a product of three matrices,
$(2\theta+\theta^2)\,|\mathsf R|^{\mathsf T}|M|\,|\mathsf R|$ with
$\theta=nu/(1-nu)$ and $u=2^{-53}$, and checks dominance after
subtracting the error from the diagonal and adding it to the
off-diagonal sums. The exact certificate is run wherever the width $n-r$
is at most $6000$, and by the structured construction of Appendix
\ref{app:certificates} in the three largest sectors of the triple
$(4,8,8)$. Where the dense exact and floating-point certificates both run they agree to six digits in the worst margin. Three sectors rest on the floating-point certificate alone, $k=8$ and $9$ of $(8,4,8)$ and $k=10$ of $(4,8,8)$, with worst margins between $0.61$ and $0.84$ against rounding allowances below $3\times10^{-3}$ of the diagonal entries.

The gap of an open chain $A\cup B$ is certified in the same way. For
spin $s$ let $\mathsf A$ be the matrix of $H_{AB}$ in the diagram basis
of Lemma \ref{lem:kerdiag},
$\mathsf A_{ij}=\langle d_i|H_{AB}|d_j\rangle$, which is rational with
denominator dividing the least common multiple $\Lambda$ of the binomial
coefficients $\binom{p+1}{m}$, and $\mathsf S$ the Gram matrix. The
kernel diagrams of $H_{AB}$ span an $r$-dimensional subspace on which
$d\Lambda\mathsf A-\Lambda\mathsf S$ is negative definite, and if that
integer matrix has exactly $r$ negative eigenvalues and no zero
eigenvalue then, by the inertia of the generalized eigenproblem
$\mathsf Ax=\lambda\mathsf Sx$, the kernel of $H_{AB}$ in this spin
sector has dimension exactly $r$ and every other eigenvalue exceeds
$1/d$. Lemma \ref{lem:certificate} applies verbatim.

\subsection{Rank three}\label{sec:gap3}
Blocks of $3$ and $6$ sites in the tiles $(3,6)$ and $(3,6,6)$, of $3$
and $5$ cells. Every nonnegative combination of $3$ and $5$ covers every
$\Nc\ge8$, and $\Nc=7$ is not covered, the Frobenius number of $3$ and
$5$ being $7$. In every concatenation of tiles a $3$-block has two
$6$-blocks as neighbors and a $6$-block has neighbors $(3,6,3)$,
$(3,6,6)$ or $(6,6,3)$, and no three $6$-blocks are consecutive. The
open chains that occur are the unions of $9$ and $12$ sites. Table
\ref{tab:gap3} lists the computed cosines and gaps by spin sector with
the certified bounds. The row sums of $C$ are at most
$\frac23+\frac{13}{40}=\frac{119}{120}$, so $\rho(C)\le\frac{119}{120}$,
and with $g\ge\frac1{10}$ Lemma \ref{lem:cycle} gives
$\gamma(H_3)\ge\frac12\cdot\frac1{10}\cdot\frac1{120}=\frac1{2400}$ for
every $\Nc\ge8$. The spectral radius of the cycle weighted by the
certified bounds, over the $124$ distinct concatenations of up to six
tiles, is $0.9792$, attained at $(3,6,3,6)$, and weighted by the
computed cosines it is $0.9713$.

\begin{table}[t]
\centering\small
\caption{Rank $3$. Largest nontrivial principal cosine by number of cups
$k$ (spin $s=n/2-k$) for the three triples, with the sizes $|X|$, $|Y|$,
$|Z|$ of the diagram lists, and the smallest gap of the two open chains
over all spin sectors. Every bound is certified by the exact integer
certificate, with the worst dominance margin in the last column.}
\label{tab:gap3}
\begin{tabular}{lcccccl}
\toprule
triple & $k$ & $|X|$ & $|Y|$ & $|Z|$ & cosine & certificate \\
\midrule
$(3,6,3)$, bound $5/16$ & 3 & 15 & 15 & 1 & 0.300941 & exact, margin 0.9999\\
 & 4 & 60 & 60 & 21 & 0.308618 & exact, margin 0.9994\\
 & 5 & 100 & 100 & 61 & 0.229208 & exact, margin 0.9980\\
 & 6 & 54 & 54 & 41 & 0.149683 & exact, margin 0.9989\\
$(3,6,6)$, bound $13/40$ & 4 & 19 & 24 & 1 & 0.300880 & exact, margin 0.9996\\
 & 5 & 117 & 127 & 34 & 0.320694 & exact, margin 0.9951\\
 & 6 & 298 & 288 & 146 & 0.318645 & exact, margin 0.9766\\
 & 7 & 316 & 286 & 194 & 0.278068 & exact, margin 0.9604\\
$(6,3,6)$, bound $2/3$ & 4 & 19 & 19 & 1 & 0.636909 & exact, margin 0.9999\\
 & 5 & 117 & 117 & 34 & 0.662689 & exact, margin 0.9988\\
 & 6 & 298 & 298 & 146 & 0.652456 & exact, margin 0.9948\\
 & 7 & 316 & 316 & 194 & 0.636643 & exact, margin 0.9915\\
\midrule
open chain & sites & \multicolumn{3}{c}{smallest gap, all sectors} & bound & certificate\\
\midrule
$(3,6)$ & 9 & \multicolumn{3}{c}{0.30235} & $1/10$ & exact, margin 0.9997\\
$(6,6)$ & 12 & \multicolumn{3}{c}{0.21758} & $1/10$ & exact, margin 0.9936\\
\bottomrule
\end{tabular}
\end{table}

\subsection{Rank four}\label{sec:gap4}
Blocks of $4$ and $8$ sites. The edge weight across a $4$-block is
bounded by $\alpha=363/512$, since its neighbors are $8$-blocks in every
concatenation, and across an $8$-block by $\beta=183/512$, which bounds
$c(4,8,4)$, $c(4,8,8)$ and $c(8,8,4)$. The two tiles have the edge
patterns $(\beta,\alpha,\beta)$, which is the block sequence $(8,4,8)$ of
$20$ sites and $5$ cells, and
$(\beta,\alpha,\beta,\beta,\alpha,\beta,\alpha,\beta,\beta,\alpha,\beta)$,
the block sequence $(8,4,8,8,4,8,4,8,8,4,8)$ of $72$ sites and $18$
cells. No two $4$-blocks and no three $8$-blocks are ever consecutive,
in the tiles or across their junctions. Every $\Nc\ge68$ is a
nonnegative combination of $5$ and $18$, and $67$ is not. Row sums do
not suffice here, since $\alpha+\beta>1$, and the spectral radius is
bounded by a Perron witness. For a symmetric nonnegative matrix $C$ and
a positive vector $x$ with $Cx\le\vartheta x$ one has
$\rho(C)\le\vartheta$. The witness is the integer vector
$(10000,13500,13500)$ on the first tile and
$(10000,13960,14609,13097,21958,24305,24305,21958,13097,14609,13960)$ on
the second, concatenated, and the inequality $Cx\le\frac{999}{1000}x$
was checked in exact rational arithmetic on every junction of two
tiles, which covers every concatenation. The spectral radius of the
bound-weighted cycle over $253$ concatenations is $0.99794$, and of the
cosine-weighted cycle $0.9920$. The open chains are $(4,8)$ and
$(8,4)$ of $12$ sites and $(8,8)$ of $16$ sites, with gaps at least
$\frac1{16}$. Lemma \ref{lem:cycle} gives
$\gamma(H_4)\ge\frac12\cdot\frac1{16}\cdot\frac1{1000}=\frac1{32000}$
for every $\Nc\ge68$. Table \ref{tab:gap4} lists the computed values and
the certificates.

\begin{table}[t]
\centering\small
\caption{Rank $4$. As Table \ref{tab:gap3}. The cosines of the $20$-site
triples were computed by two independent routes, an operator route on
the full $S^z$ sectors and the diagram route, which agree to $10^{-12}$
where both reach. Certificates: exact where the width is at most $6000$
and, by the structured construction of Appendix \ref{app:certificates},
in the three largest sectors of $(4,8,8)$, and floating point with the
a priori rounding bound otherwise.}
\label{tab:gap4}
\begin{tabular}{lcccccl}
\toprule
triple & $k$ & $|X|$ & $|Y|$ & $|Z|$ & cosine & certificate \\
\midrule
$(4,8,4)$, bound $183/512$ & 3 & 31 & 31 & 1 & 0.319867 & exact, margin 1.000\\
 & 4 & 227 & 227 & 56 & 0.349709 & exact, margin 1.000\\
 & 5 & 802 & 802 & 382 & 0.342598 & exact, margin 0.999\\
 & 6 & 1621 & 1621 & 1064 & 0.297362 & exact, margin 0.995\\
 & 7 & 1877 & 1877 & 1458 & 0.236263 & exact, margin 0.989\\
 & 8 & 861 & 861 & 720 & 0.178799 & exact, margin 0.994\\
$(4,8,8)$, bound $183/512$ & 4 & 39 & 60 & 1 & 0.319861 & exact, margin 1.000\\
 & 5 & 473 & 612 & 104 & 0.355097 & exact, margin 0.998\\
 & 6 & 2562 & 2932 & 1064 & 0.355096 & exact, margin 0.983\\
 & 7 & 7760 & 8231 & 4406 & 0.354268 & exact, margin 0.994\\
 & 8 & 14336 & 14520 & 9707 & 0.348223 & exact, margin 0.980\\
 & 9 & 15761 & 15546 & 11780 & 0.303408 & exact, margin 0.959\\
 & 10 & 7058 & 6878 & 5518 & 0.256376 & float, margin 0.632\\
$(8,4,8)$, bound $363/512$ & 4 & 39 & 39 & 1 & 0.681796 & exact, margin 1.000\\
 & 5 & 473 & 473 & 104 & 0.707107 & exact, margin 0.999\\
 & 6 & 2562 & 2562 & 1064 & 0.706847 & exact, margin 0.992\\
 & 7 & 7760 & 7760 & 4406 & 0.706098 & exact, margin 0.946\\
 & 8 & 14336 & 14336 & 9707 & 0.703583 & float, margin 0.807\\
 & 9 & 15761 & 15761 & 11780 & 0.698868 & float, margin 0.611\\
 & 10 & 7058 & 7058 & 5518 & 0.691828 & exact, margin 0.787\\
\midrule
open chain & sites & \multicolumn{3}{c}{smallest gap, all sectors} & bound & certificate\\
\midrule
$(4,8)$ & 12 & \multicolumn{3}{c}{0.24964} & $1/16$ & exact, margin 0.9971\\
$(8,8)$ & 16 & \multicolumn{3}{c}{0.17951} & $1/16$ & exact, margin 0.8245\\
\bottomrule
\end{tabular}
\end{table}

For the symmetric triple $(8,4,8)$ the lists $X$ and $Y$ are mirror
images, $M(\tau)$ commutes with the mirror, and the certificate is run on the mirror-even and mirror-odd halves $\tau G_{XX}\pm G_{XY}$ separately. The negative direction of a mirror-fixed diagram of $Z$ is mirror-odd and each mirror pair in $Z$ contributes one even and one odd direction, so the even half must show $(r-f)/2$ negative eigenvalues and the odd half $(r+f)/2$, where $f$ is the number of mirror-fixed diagrams in $Z$. The largest constant of rank $4$,
$c(8,4,8)=0.7071068$, equals $1/\sqrt2$ to the fourteen digits computed.
It is the boundary overlap at which the martingale method of
Nachtergaele \cite{nachtergaele1996}, applied to this chain in an
earlier attempt with increments of four sites, becomes inconclusive, and
the bound $363/512$ clears it only because $(363/512)^2=0.50266>\frac12$.
A sharper tiling that needed a bound below $1/\sqrt2$ on this triple
would fail. Why the value is $1/\sqrt2$ is not understood.

\subsection{Remarks}\label{sec:gapremarks}
The constants are conservative at every step, as the computed cosines,
radii and gaps above show against their bounds. Larger
blocks would improve every constant at the price of larger
computations, since the next tile of rank $4$ needs $24$-site chains. A
blocked Knabe criterion \cite{knabe1988,gosset2016} with blocks of four
sites fails at rank $4$, the finite-size gap on the block being $0.13$
short of the threshold. The parent-Hamiltonian gap theorem for normal
and block-normal matrix product states \cite{rozman2026} does not apply,
because the kernel of $H_p$ on an open chain grows with the length,
through the free spins, and is not the ground space of a matrix product
state of fixed bond dimension. At rank $4$ the lowest in-sector
excitation at every computed size from $8$ to $24$ sites is a twofold
multiplet at a size-dependent pair of opposite momenta with total spin
equal to the sector magnetization $L/4$, at the energies $0.2743$,
$0.1289$, $0.1128$, $0.1011$ and $0.1019$, and Theorem \ref{thm:gap34}
shows that it stays above $1/32000$. In the designated sector at higher
ranks the computed gaps level off, $0.0927$, $0.0907$ and $0.0876$ at
rank $5$ for four to six cells, $0.0805$ and $0.0778$ at rank $6$ for
four and five cells, $0.0724$ and $0.0722$ at rank $7$ for four and five
cells, and the overlap constant of a one-cell middle block between two-cell
blocks climbs with the rank, $0.51$, $0.66$, $0.71$, $0.75$ and $0.77$
at ranks $2$ to $6$, so that explicit constants from rank $5$ on would
need middle blocks of two cells or more and overlap computations on
chains of at least $6p$ sites.

\section{The kernel by magnetization sector}\label{sec:sectors}
Corollary \ref{cor:field} states that the kernel of $H_p$ is empty in
every sector with fewer than $\Nc$ down spins. Table \ref{tab:kernel}
records the kernel dimension sector by sector at small sizes, counted as
the eigenvalues below $10^{-9}$ of the sector Hamiltonian, as a check of
the corollary and an illustration of the larger kernels in the sectors
between the designated one and its spin-reversed image. These contain
the states with flipped free spins of the crystals noted by Hida and
Affleck \cite{hida2005} and further states beyond them. At $L=9$, $p=3$
and four down spins the flipped free spins span $9$ of the $18$ kernel
dimensions, and the product of four adjacent singlets with the ninth
spin up is a kernel state outside that span. Theorem \ref{thm:fullgap}
bounds the energy above all of these states at once.
\begin{table}[h]
\centering\small
\caption{Dimension of $\ker H_p$ by number of down spins $n$. The
designated sector $n=\Nc$ is the first nonzero entry and holds exactly
$p$ states.}
\label{tab:kernel}
\begin{tabular}{llc}
\toprule
$(p,L)$ & $\Nc$ & $\dim\ker H_p$ for $n=0,1,2,\dots$ up to $L/2$\\
\midrule
$(3,9)$ & 3 & 0, 0, 0, 3, 18\\
$(3,12)$ & 4 & 0, 0, 0, 0, 3, 36, 68\\
$(4,8)$ & 2 & 0, 0, 4, 24, 38\\
$(4,12)$ & 3 & 0, 0, 0, 4, 69, 216, 306\\
$(5,10)$ & 2 & 0, 0, 5, 50, 130, 172\\
\bottomrule
\end{tabular}
\end{table}

\section{Outlook}\label{sec:outlook}

Localized-magnon completeness. The dictionary, the motif and the cascade
are not specific to one dimension. Placement identities from a
frustration-free window multiplet, a gap-language support
characterization and a universal motif removed by induction are
candidates for the flat-band magnon systems, where completeness at
saturation is the standing open problem \cite{honecker2020,schnack2020},
and the sawtooth chain with its conjectured degeneracy formula \cite{krivnov2014} is the natural first target.

Sharper constants. The triangular basis of Section \ref{sec:basis} turns every open-chain
kernel into a coordinate subspace, and a sharper bound on the norm of
the cut operator $R$, or a construction that exposes fewer than three
bonds, would shorten the blocks of the proof from thousands of sites to
a few cells and give explicit constants at every rank.

\appendix
\section{The count at two cells: the complete row inventory}\label{app:nc2}
Here $p\ge3$, as in Theorem \ref{thm:exhaustion}, and $L=2p$ with two down spins, and the support equals the union
(Remark \ref{rem:nc2}). Position-indexed union amplitudes, indices
modulo $2p$, are
\[
\begin{gathered}
\Lambda_b=a(\{b,\,b{+}p\}),\quad b\in\mathbb{Z}_{2p},\quad
\Lambda_b=\Lambda_{b+p}\ \ (p\text{ lattice amplitudes}),\\
\mu_b=a(\{b,\,b{+}p{-}1\}),\quad b\in\mathbb{Z}_{2p},
\end{gathered}
\]
with $2p$ distinct near-pair amplitudes, since
$\{b,b{+}p{-}1\}=\{b',b'{+}p{-}1\}$ forces $b'=b$ because
$2p-2\not\equiv0\bmod 2p$. In the cube language of Section
\ref{sec:togglefan}, cube $t$ has the vertices $\lambda_t=\{t,t{+}p\}$
($\chi=00$), $\lambda_{t+1}=\{t{+}1,t{+}p{+}1\}$ ($\chi=11$),
$x_t(10)=\{t{+}1,t{+}p\}$ with amplitude $\mu_{t+1}$ and $x_t(01)=\{t,t{+}p{+}1\}$ with amplitude $\mu_{t+p+1}$.

\begin{proposition}[Complete list of dictionary rows at $\Nc=2$]
\label{prop:inventory}
Every dictionary row $(W,E,k)$ is of exactly one of the following types.
\begin{itemize}[leftmargin=2.2em]
\item[$(0)$] $k=0$, both downs outside $W$. The two downs lie in the
complementary arc of $p-1$ sites at distance at most $p-2$. The row has
one term and removes that off-support amplitude, an instance of Lemma
\ref{lem:longgap}. It has no union content.
\item[$(1)$] $k=1$, exterior down at $e$, $W$ avoiding $e$. The left end
$u$ of $W$ ranges over $[e+1,\,e+p-1]$, which is $p-1$ window positions.
A placement $q$ survives if and only if both cyclic gaps of $\{e,q\}$
lie in $[p-1,p+1]$, that is $q\in\{e{+}p{-}1,\,e{+}p,\,e{+}p{+}1\}$. Every
other placement is off the support, because a distance of at most $p-2$
gives a gap of at least $p+2$, and vanishes by Lemma \ref{lem:longgap}
directly, so the cascade is not needed at two cells. Every such $W$
contains all three surviving placements, since $W=[u,u+p]$ contains
$e{+}p{-}1$ exactly when $u\ge e-1$ and contains $e{+}p{+}1$ exactly when
$u\ge e+1$, both true for every $u$ in the range. So all $p-1$ window
positions give the same row,
\begin{equation}
(\mathrm{R1}_e)\qquad \mu_e+\Lambda_e+\mu_{e+p+1}=0,
\end{equation}
which gives $2p$ distinct rows.
\item[$(2)$] $k=2$, $E$ empty. Every window $W=[u,u+p]$ gives a row over
the pairs inside the window. A pair at distance at most $p-2$ is off the
support, and a pair at distance $p+1$ does not fit in a window of $p+1$
sites, so the surviving pairs are exactly $(u,u{+}p{-}1)$, $(u,u{+}p)$ and
$(u{+}1,u{+}p)$,
\begin{equation}
(\mathrm{R2}_u)\qquad \mu_u+\Lambda_u+\mu_{u+1}=0,
\end{equation}
again $2p$ distinct rows.
\end{itemize}
\end{proposition}
\begin{proof}
$k\le2=\Nc$. The three cases enumerate $k=0,1,2$, and within each the
surviving placements are computed above.
\end{proof}

\begin{remark}[Seam structure]\label{rem:seam}
For Proposition \ref{prop:count2} only the validity of the rows used
matters, each being an instance of \eqref{eq:dict}. Completeness is
descriptive, since extra rows could only lower the dimension, which the
crystals already bound below. The translation to cube indices has a seam.
With $m^{10}_t=\mu_{t+1}$ the amplitude of $x_t(10)$ and $m^{01}_t=\mu_{t+p+1}$ the amplitude of $x_t(01)$,
the $4p$ rows above are exactly the four families
$m^{10}_{t-1}+\Lambda_t+m^{10}_t$, $m^{01}_{t-1}+\Lambda_t+m^{01}_t$,
$m^{10}_{t-1}+\Lambda_t+m^{01}_t$ and $m^{01}_{t-1}+\Lambda_t+m^{10}_t$,
indices modulo $p$, one instance per $t$ each. What swaps at the seam is
the row type. For $t\in[1,p-1]$ the two families with equal superscripts are the two-down-window rows $\mathrm{R2}_t,\mathrm{R2}_{t+p}$ and the two families with unequal superscripts are the one-exterior-down rows $\mathrm{R1}_t,\mathrm{R1}_{t+p}$.
At $t=0$ the roles exchange. The position-indexed inventory has no seam.
The fan rows of Lemma \ref{lem:fan} are the two-cell instances of
$\mathrm{R1}$: at $\lambda_t$ with mover $h=t$ the fan row is
$\mathrm{R1}_{t+p}$, and with mover $h=t+p$ it is $\mathrm{R1}_t$.
\end{remark}

The proof of Proposition \ref{prop:count2} in Section \ref{sec:count3}
uses exactly these rows. Crystal $t$ has $m_{t+1}=-1$, the other $m$
zero, $\Lambda_t=\Lambda_{t+1}=+1=(-1)^{\Nc}$ and the other $\Lambda$
zero, which satisfies every relation.

\section{Computer verification of the exhaustion proof}\label{app:verification}
Independently of the proofs, checking programs verify, instance by instance, the union characterization in
both directions, the presence of the motif exactly off the union, every
cascade instance including the bookkeeping of the survivors under the
window shift, the
surviving placements of every toggle window, the legal set of every fan,
the nullspace dimension $p$ of the full constraint system and its
equality with the crystal span, and the Hamiltonian bridge, namely that
the operator $H_p$ built from the top-spin projector on $p+1$ sites has
in-sector kernel of dimension $p$, equal to the crystal span by
principal angles and to the dictionary nullspace. The checks pass at
$p=3$ ($\Nc=2,\dots,8$), $p=5$ ($\Nc=2,\dots,6$), $p=6$, $7$ and $8$
($\Nc=2,\dots,5$), and, for the combinatorial statements alone, at $p=4$ for
$\Nc=3,\dots,12$, over $5.4\times10^6$ support configurations, the
Hamiltonian bridge at $p=4$ reaching $\Nc=3$. A separate program certifies the complete two-cell row
classification of Proposition \ref{prop:inventory}, the containment of
all three surviving placements at every window position, the census of
$2p+2p$ rows, the seam type swap of Remark \ref{rem:seam} and the
completeness bijection, at $p=3,\dots,8$. Combinatorial assertions are
exact integer and set arithmetic. The linear-algebra statements use
floating-point thresholds between $10^{-6}$ and $10^{-9}$ with wide
observed margins, and the rank statements were reproduced in exact
arithmetic, as the rank of the constraint matrix modulo the prime
$1000003$ with zero residual of the crystal vectors, at
$(p,\Nc)=(3,2),(3,3),(3,4),(4,3)$ in an independent implementation. The
programs certify the tested ranks only. All other $(p,\Nc)$ rest on the
analytic argument alone, and in particular the dictionary at arbitrary
$p$ rests on the Dicke derivation of Lemma \ref{lem:dictionary}. An
implementation written from the proof text alone reproduced every check
($290$ of $290$, with negative controls). Every combinatorial statement
of the proof of Theorem \ref{thm:sectorgap} was checked exhaustively
over every configuration of every sector at ranks $2$ to $6$ on rings of
up to $24$ sites, and every inequality of that proof was evaluated on
the first excited states and on random vectors at seven sizes. The checking programs, their records and the logs are available from the author on request.

\section{The certificates of Theorem \ref{thm:gap34}}\label{app:certificates}
The scale of the trial matrix matters for the dense rank-four overlaps. At $2^{20}$ in place of $2^{26}$ the rounding error, of relative order $\sqrt n\sqrt{\lambda_{\max}}\,2^{-20}$
against the diagonal, exceeds one from widths of about $4000$ on at
condition numbers near $10^6$, and the dominance test fails although the
inertia is correct.

For the three largest sectors of the triple $(4,8,8)$, of orders up to
$31\,307$, the dense construction of Section \ref{sec:inertia} exceeds
the width $6000$, and for the two largest, of orders $28\,856$ and
$31\,307$, it needs about $17$ GB, because the pencil holds the Gram block $G_{ZZ}$ of
the shared diagrams four times. A structured construction avoids this.
Order the lists as $X=Z\cup X'$ and $Y=Z\cup Y'$. Over the coordinates
$(Z,X',Z,Y')$ take trial columns of two kinds, $(\zeta,0,\zeta,0)$ with
$\zeta$ running over the eigenvectors of $G_{ZZ}$, and
$(-K_X\gamma,\gamma,-K_Y\delta,\delta)$ with $K_X=G_{ZZ}^{-1}G_{ZX'}$,
$K_Y=G_{ZZ}^{-1}G_{ZY'}$ and $(\gamma,\delta)$ running over the
eigenvectors of the Schur-complement pencil
$\bigl(\begin{smallmatrix}\tau S_{XX}&S_{XY}\\S_{YX}&\tau S_{YY}\end{smallmatrix}
\bigr)$, $S_{XX}=G_{X'X'}-G_{X'Z}K_X$ and likewise for the other blocks.
In exact arithmetic $\mathsf R^{\mathsf T}M(\tau)\mathsf R$ is then block
diagonal with the blocks $2(1+\tau)G_{ZZ}$ and the Schur pencil, so after
whitening both blocks it is close to a multiple of the identity, the two
eigendecompositions have orders $|Z|$ and $|X'|+|Y'|$ in place of
$|X|+|Y|$, which is $11\,780$ and $7\,747$ in place of $31\,307$ in the
largest sector, and only the six distinct Gram blocks are stored, with a
peak memory of about $8$ GB. The product $\mathsf R^{\mathsf T}M(\tau)\mathsf R$
is recovered exactly: its floating-point value with the a priori bound
of Section \ref{sec:inertia} fixes every entry up to an integer
correction of known size, and the correction is reconstructed from the
residues of the product modulo five primes below $2^{17}$, the product of the first four of which exceeds four times the a priori bound, the fifth fixing the sign, each modular product being exact
in double precision because both factors are reduced modulo the prime
first and every intermediate integer then stays below $2^{53}$.
Dominance is then checked on the exact integers. The construction was
tested against the dense exact product entry by entry on the rank-$3$
triple $(3,6,6)$ and on the sectors $k\le7$ of $(4,8,8)$, and fails, as
it must, when the bound is lowered below a computed cosine. It is
written for asymmetric triples. For the symmetric triple $(8,4,8)$ the
mirror-split dense route of Section \ref{sec:gap4} is used.

\section*{Code and data availability}
The verification programs, the certificates of Theorem \ref{thm:gap34} with their records and logs, the check records of Appendix \ref{app:verification} and the small-size spectra are available from the author on request.

\end{document}